%% file: manuscript_IEEE.tex
\documentclass[journal,twoside,web]{ieeecolor}
\usepackage{generic}
\usepackage{cite}
\usepackage{amsmath,amssymb,amsfonts}
\usepackage{algorithmic}
\usepackage{graphicx}
\usepackage{algorithm,algorithmic}
\usepackage{svg}

\usepackage{multirow}
\usepackage{textcomp}
\usepackage{graphicx}
\usepackage{booktabs}
\usepackage{subcaption}
\usepackage{hyperref}
\hypersetup{
    colorlinks=true,
    citecolor=[rgb]{0.2, 0.4, 1},  
    linkcolor=black,
    urlcolor=blue
}
\usepackage{cleveref}
\crefname{figure}{Fig.}{Figs.}
\Crefname{figure}{Fig.}{Figs.}
\crefname{table}{Tab.}{Tabs.}
\Crefname{table}{Tab.}{Tabs.}
\crefname{section}{Sec.}{Secs.}
\Crefname{section}{Sec.}{Secs.}

\def\BibTeX{{\rm B\kern-.05em{\sc i\kern-.025em b}\kern-.08em
    T\kern-.1667em\lower.7ex\hbox{E}\kern-.125emX}}
\begin{document}

\title{Scaling Context in Blood Glucose Prediction with Multi-task Transformers and Unified Clinical Tokenization}

\author{Knut J. Strommen, Maria Panagiotou, Lorenzo Brigato, Stavroula Mougiakakou, \\ and on behalf of the MELISSA consortium
\thanks{Received X; revised X; accepted X. Date of publication X; date of current version X.}
\thanks{Knut J. Strommen is with the ARTORG Center, University of Bern, Bern, Switzerland (e-mail: knut.strommen@unibe.ch). }
\thanks{Maria Panagiotou is with the ARTORG Center, University of Bern, Bern, Switzerland and the Graduate School for Cellular and Biomedical Sciences, University of Bern, Switzerland (e-mail: maria.panagiotou@unibe.ch).}
\thanks{Lorenzo Brigato is with the ARTORG Center, University of Bern, Bern, Switzerland (e-mail: lorenzo.brigato@unibe.ch).}
\thanks{Stavroula Mougiakakou is with the ARTORG Center, University of Bern, Bern, Switzerland (e-mail: stavroula.mougiakakou@unibe.ch).}}

\maketitle

\begin{abstract} 
Accurate blood glucose prediction is a key enabler of proactive diabetes self-management.
Yet, most existing models are trained on limited datasets spanning only a few weeks and involving a small number of participants, which do not reflect the complexity of real-world data from people with diabetes (PwD). 
In this work, we introduce a novel tokenizer and multi-task objective designed for transformers to handle the heterogeneity and incompleteness of real-world, incomplete data across diverse populations of PwD, glycaemic profiles, and treatment regimens. 
Our tokenizer incorporates both short- and long-term contextual information through specialised token mechanisms, including historical glycaemic patterns and demographic or clinical features. 
We evaluated the model on several datasets, including crowd-sourced, long-duration data from continuous glucose monitors, and demonstrate that, when provided with sufficient context, it substantially outperforms relevant baselines in forecasting accuracy.
In addition, we show strong performance under multivariate conditions and effective early warning capabilities for hypo- and hyperglycaemic events. 
Our results suggest that effectively leveraging longer context and multi-task learning increases the feasibility and practicality of model deployment in real-world settings.
Our code is available at \url{https://github.com/AIHNlab/BG_forecasting}.
\end{abstract}


\section{Introduction}
\label{sec:introduction}

Accurately forecasting future blood glucose (BG) levels is critical for proactive diabetes self-management, enabling timely prevention of hypo- and hyperglycaemic events and supporting treatment optimisation.
Over the past decades, a plethora of models have been proposed, which can be broadly grouped into physiological and data-driven approaches.

\textbf{Physiological models,} such as the Hovorka model \cite{hovorka2004non-linear}, the Dalla Man meal simulation model \cite{dalla2007meal}, and the Bergman minimal \cite{bergman1979quantitative},  use systems of differential equations (compartmental models) to describe glucose–insulin dynamics and related metabolic processes. 
These models are interpretable and grounded in physiology, making them clinically attractive.
However, they require individualised parameter tuning, struggle with incomplete or noisy data, and often fail to generalise across diverse populations of people with diabetes (PwD).

\textbf{Data-driven models} encompass statistical methods, as well as classical and modern machine learning - ML (e.g., deep learning - DL) approaches. Early work used autoregressive (AR) models \cite{sparacino2007glucose}, sometimes incorporating exogenous inputs such as carbohydrate - CHO intake or insulin dosing (ARX models) \cite{finan2009experimental, daskalaki_early_2013, daskalaki_real-time_2012}. 
Other techniques included support vector regression \cite{hamdi2018accurate,khan2017methods}, Gaussian processes \cite{tomczak2016gaussian}, kernel adaptive filters \cite{yu2018online,georga2019short}, and decision tree–based models \cite{midroni2018predicting,jeon2020predicting,mayo2019glycemic}. 
More recently, DL architectures, such as feed-forward neural networks \cite{vehi2020prediction,ali2018continuous,mayo2019glycemic}, recurrent neural networks (RNNs) \cite{mougiakakou_real_2005} including long short-term memory (LSTM) variants \cite{mirshekarian2019lstms,sun2018predicting,de2019prediction,martinsson2020blood}, temporal convolutional networks \cite{jaloli_long-term_2022,zhu2018deep}, and transformers \cite{lee2023glucose,acuna2023analyzing}, have demonstrated improved capacity for capturing non-linear dynamics and interactions across modalities.
Recent studies have begun to explore large language model (LLM)-based approaches for BG prediction in type 1 diabetes (T1D), including the adaptation of general-purpose time-series LLM architectures such as Time-LLM and Chronos to continuous glucose monitor (CGM)-based forecasting \cite{mahmoudi2026diabllm, lara2025personalized}.
However, their effectiveness and practical advantages for time-series forecasting remain unclear, and the use of LLMs for time-series forecasting is still an open question \cite{tan2024language}.

Despite these advances, both classical and ML–based methods remain constrained by small, curated datasets with narrow inclusion criteria, limited integration of demographic or clinical metadata, and an assumption of complete feature availability, leading to reduced robustness when faced with missing data or the variability of real-world conditions.

Across head-to-head benchmarks, there is no single best architecture for BG forecasting when models are evaluated under matched pipelines.
GLYFE’s standardised comparison on the OhioT1DM dataset \cite{marling_ohiot1dm_nodate} and on 10 in-silico adults generated with the UVA/Padova Type 1 Diabetes Metabolic Simulator (T1DMS) found that “no model outperforms the others in every category” with each method trading off metrics across horizons\cite{de_bois_glyfe_2022}.
Extending this to a broader, more heterogeneous benchmark, Sergazinov et al.’s GlucoBench curated five public 5-minute CGM datasets spanning T1D, type 2 diabetes (T2D), and mixed T2D/non-diabetes cohorts, and showed that the top-performing approach is task- and dataset-dependent: ARIMA/linear regression often led predictive accuracy, whereas other models (e.g., Latent ODE/Transformer and Gluformer/TFT) led on specific datasets with longer observation histories \cite{sergazinov2023glucobench}.
Likewise, Xie \& Wang \cite{xie_benchmarking_2020} reported no significant advantage of contemporary ML/DL models over a classical ARX baseline on the OhioT1DM dataset.
Using Dexcom G6 CGM-only data, Prendin et al. \cite{prendin_forecasting_2021} compared 30 linear and non-linear algorithms and showed that the best linear (individualised ARIMA) and the best non-linear (individualised fNN) achieved statistically indistinguishable root mean squared error (RMSE), with individualised ARIMA also leading hypoglycaemia detection, with a Monte-Carlo analysis confirming no significant differences between top linear and non-linear models. 
Complementing this, Tena et al.’s comparison of 12 modern neural networks under identical preprocessing and splits found overlapping confidence intervals and clinically negligible gaps (e.g., $\sim$3.8–4.0 mg/dL RMSE spread at 30 minutes), even after formal statistical tests (scmamp, MCS, SPA) \cite{tena_ensemble_2021}.

Notably, recent large-scale evaluations in general time-series forecasting have likewise reported diminishing performance gains across neural-based methods \cite{brigato2026there}.
Given this convergence in performance, the question arises: how can we make meaningful progress beyond these diminishing returns?
We argue that the focus should shift away from designing increasingly complex architectures and toward developing models that can operate effectively under real-world conditions.
This includes designing architectures that explicitly support robustness to incomplete or noisy data, integration of multiple data modalities, and seamless adaptation across diverse populations of PwD.
In addition, progress will require training on larger, mixed cohorts that encompass the full spectrum of glycaemic profiles,  treatment regimens, and device types.

We address these challenges by introducing a novel Unified Clinical Tokenizer (UCT), explicitly designed for transformer architectures and a multi-task training objective for BG prediction, embracing the complexity of free-living data and generalising across glycaemic profiles and different populations with diabetes.
The \textbf{main contributions} of this work are:

\begin{enumerate}

    \item \textbf{A conceptual shift in BG forecasting research} towards modelling approaches that leverage long-term, heterogeneous, multimodal, real-world clinical data, motivated by the marginal gains of current BG forecasting models.
    
    \item \textbf{A Multi-task Transformer with a Unified Clinical Tokenizer (MT-UCT)} combining long-term historical CGM, insulin, and CHO data with demographic and clinical metadata, explicitly designed to instantiate the proposed conceptual shift methodologically.

    \item \textbf{Operational robustness analysis} including performance with multimodal features and event-level evaluation of hypo-/hyperglycaemia alarms.

    \item \textbf{Comprehensive benchmarking} across 12 publicly available datasets, including large-scale, crowdsourced, long-term CGM records.
\end{enumerate}

\section{Methods}
\label{sec:methods}

\begin{figure*}[t]
    \centering
    \includegraphics[width=\linewidth]{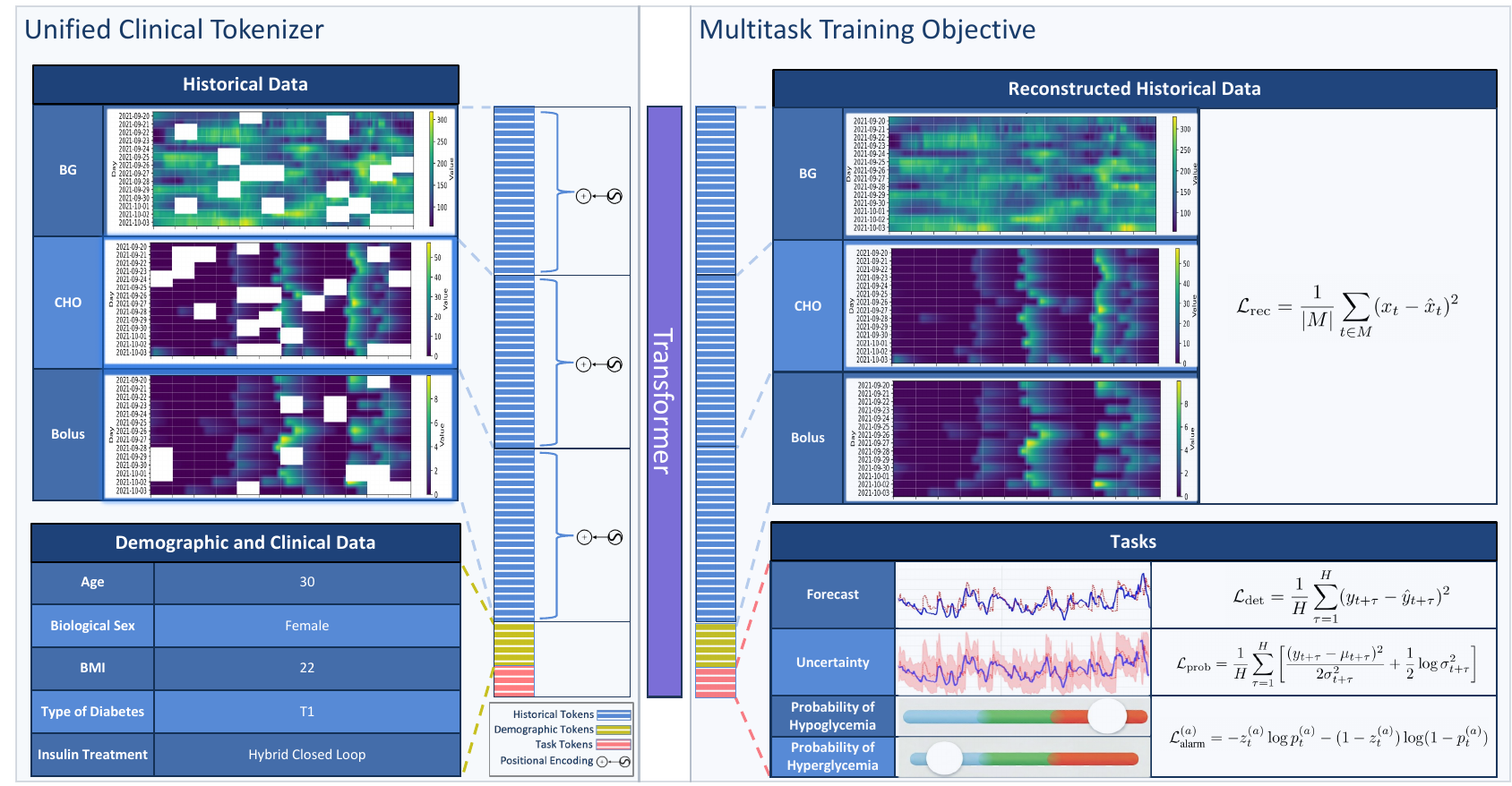}
    \caption{\textbf{Overview of the MT-UCT architecture.}
    Historical CGM, CHO, and insulin data are embedded as temporal tokens, combined with demographic and clinical tokens, and processed through an encoder-only transformer. Specialised heads reconstruct masked inputs, forecast future glucose with uncertainty estimates, and output event probabilities for hypo- and hyperglycaemia.
    }
    \label{fig:architecture}
\end{figure*}

\subsection{Preliminaries}
The model builds on an encoder-only Transformer \cite{vaswani_attention_2017} consisting of stacked layers of multi-head self-attention and feed-forward networks. 
Each attention head computes context-dependent representations via scaled dot-product attention:

\begin{equation}
\text{Attention}(Q, K, V) = \text{softmax}\!\left(\frac{QK^\top}{\sqrt{d_k}} + M\right)V,
\end{equation}

where $Q$, $K$, and $V$ denote the query, key, and value matrices, and $M$ is an additive attention mask that regulates token visibility.
Standard Transformers use $M$ to block attention to padding or future tokens.
Here, we extend this mechanism to handle missing data by setting $M_{ij} = -\infty$ whenever token $i$ should not attend to token $j$, thereby preventing visible tokens from attending to missing inputs while allowing masked tokens to attend to observed context during reconstruction.

The Transformer architecture provides several properties that make it well-suited to modelling real-world clinical data.
It supports heterogeneous token types, explicit handling of missing features through dedicated missing tokens, the use of task-specific tokens for multi-task learning, and variable-length historical context.
Building on these properties, our implementation introduces a custom tokenizer that represents multimodal clinical inputs within a unified token sequence.
Historical tokens capture temporal glucose patterns, demographic and clinical tokens represent person-specific attributes, a forecast token supports future glucose prediction and uncertainty estimation, and alarm tokens act as probabilistic indicators of imminent hypo- or hyperglycaemic events.
An overview of the overall architecture is provided in \Cref{fig:architecture}.
The following sections provide a detailed description of the tokenisation scheme and multi-task training objectives.

\subsection{Unified Clinical Tokenizer}

\subsubsection{Historical data}
Historical tokens represent past glucose measurements, CHO intake, and insulin administration over a fixed-length time window.
They enable the model to learn both temporal patterns within each modality, such as circadian variation or post-prandial glucose excursions, and interactions between them, such as how insulin timing and dosage influence glucose dynamics.
This context captures individual glycaemic response patterns and allows the model to interpret new inputs in relation to prior responses.
Even in the absence of detailed demographic and clinical data, these dynamics often reflect latent factors such as insulin sensitivity, lifestyle, or treatment modality, helping the model recognise similar response profiles across PwD and improve predictive accuracy in varied populations.
To encode this historical context, the model represents the multivariate time series as temporally segmented and embedded sequences that capture short-term physiological dynamics within a unified latent space.

Concretely, let the input series be $\mathbf{x} \in \mathbb{R}^{B \times C \times L}$, where $B$ is the batch size, $C$ is the number of variates (e.g., glucose, CHO intake, and bolus insulin), and $L$ is the lookback length corresponding to the length of the long term historical data.
Prior to tokenisation, insulin and CHO traces are preprocessed with a centred Gaussian rolling window spanning 12 time steps (approximately one hour, $\sigma=2$) to reduce sensitivity to reporting noise and small timing misalignments.
This smoothing distributes discrete events across neighbouring time steps, ensuring that the reconstruction objective does not penalise the model for slight delays in logging or for predicting meals or insulin doses a few minutes offset from their recorded time.
After this, the sequences are divided into fixed 2-hour segments to capture short-term physiological dynamics such as post-prandial glucose excursions and insulin absorption. 
Formally, the sequence of length $L$ is reshaped into $N$ cycles of length $P$ ($L = N \cdot P$), transforming the input from $\mathbb{R}^{B \times C \times L}$ to $\mathbb{R}^{B \times (C \cdot N) \times P}$.
Each cycle, corresponding to a 2-hour window, is processed independently through a feature-specific linear embedding layer that maps it to the model’s hidden dimension $d_m$, yielding $\mathbf{z}_{\text{hist}} \in \mathbb{R}^{B \times (C \cdot N) \times d_m}$.
Standard sinusoidal positional encodings are applied separately within each feature to preserve intra-feature temporal order in the historical tokens.
If a segment is missing, due to gaps in CGM data, unreported meals, or shorter history, a dedicated missing-data token replaces the corresponding cycle.
This design enables the model to jointly reason over heterogeneous and incomplete multivariate time series while maintaining temporal structure and feature disentanglement.

\subsubsection{Demographic and Clinical Data}

Demographic and clinical tokens encode person-specific attributes that help the model account for inter-individual variability in glycaemic responses. 
The current implementation includes tokens for age, biological sex, body mass index (BMI), glycaemic  status (T1D, T2D, prediabetes, or non-diabetic), and insulin treatment modality (e.g., hybrid closed-loop systems vs. multiple daily injections). 
These features were selected for their clinical relevance and general availability across the datasets used.
For instance, BMI was included instead of separate weight and height measurements, as it was more commonly reported.
Incorporating such attributes enables the model to better adapt to heterogeneous profiles, such as a 30-year-old female with T1D using a hybrid closed-loop system vs. an older male with T2D on manual injections, who may exhibit markedly different glycaemic responses to similar inputs.
While additional variables, such as diabetes duration, comorbidities, or medication, could further improve personalisation, they were excluded due to inconsistent availability.
However, the architecture remains extensible and could, in future iterations, include such features. 
To enable the model to leverage these attributes during learning and inference, we represent each demographic and clinical feature as a learnable embedding in a shared latent space.
We next detail this process.

Let the demographic and clinical feature set be $\mathcal{D} = \{d_1, \dots, d_K\}$, where $K$ is the number of attributes.  
Categorical variables \(d^{(i)} \in \mathcal{D}_{\text{cat}}  \subset \mathcal{D}\), (e.g.,  glycaemic status), with \(K_{\text{cat}} = |\mathcal{D}_{\text{cat}}|\) are represented by dedicated linear learnable embeddings, forming $\mathbf{e}_{\text{cat}} \in \mathbb{R}^{B \times K_{\text{cat}} \times d_m}$. 
Missing or unknown values are replaced by special missing tokens to preserve consistency.  
Numerical features \(d^{(j)} \in \mathcal{D}_{\text{num}}  \subset \mathcal{D}\) (e.g., age) are projected into the same latent space using linear embedding layers, yielding $\mathbf{e}_{\text{num}} \in \mathbb{R}^{B \times K_{\text{num}} \times d_m}$,  with \(K_{\text{num}} = |\mathcal{D}_{\text{num}}|\).  
The final demographic and clinical representation is obtained by concatenation, $\mathbf{e}_{\text{demo}} = [\mathbf{e}_{\text{cat}}, \mathbf{e}_{\text{num}}] \in \mathbb{R}^{B \times K \times d_m}$, providing a unified embedding of patient-specific characteristics that condition downstream temporal processing.

\subsubsection{Task tokens}
\label{sec:task_tokens}

Task tokens represent learnable embeddings that aggregate contextual information from the encoded multimodal sequence for task-specific inference.  
Each token serves as a query that attends to the full set of historical and clinical embeddings, enabling the model to extract task-relevant summaries from the shared latent space.

Formally, a set of task tokens $\mathcal{T}_{\text{task}} = \{\mathbf{t}_{\text{forecast}}, \mathbf{t}_{\text{hypo}}, \mathbf{t}_{\text{hyper}}\}$ is introduced, where each token $\mathbf{t}_{\text{task}}^{(i)} \in \mathbb{R}^{B \times 1 \times d_m}$ corresponds to a distinct predictive objective: glucose forecasting, hypo- and hyperglycaemia alarm, respectively.  
These tokens are concatenated together with the historical, demographic, and clinical tokens, forming the extended input 
$\mathbf{z} = [\mathbf{z}_{\text{hist}}, \mathbf{e}_{\text{demo}}, \mathbf{t}_{\text{task}}] \in \mathbb{R}^{B \times ((C \cdot N) + K + 3) \times d_m}$.
The resulting 3D tensor $\mathbf{z}$ serves as the unified input to the subsequent Transformer modules.


\subsection{Multi-task training objective} \label{sec:Multi-task training objectives}

\subsubsection{Reconstruction}

Inspired by previous work on masked image reconstruction \cite{he2022masked,bachmann2022multimae}, the encoder is trained with a masked reconstruction objective over the historical input sequence.
During training, 10\% of the patch tokens are randomly artificially masked, and the model learns to reconstruct their original values from the surrounding context.
The masking is applied at the token level, and the loss is computed jointly across all masked patches.
A lightweight reconstruction head projects the contextualised token embeddings back into the input space via a linear projection layer shared across the historical tokens.

Beyond serving as a de-noising task, this objective encourages the encoder to learn a more robust and redundant representation of the underlying temporal dynamics and the relationships between different token types (e.g., CGM, CHO, and insulin inputs).
By reconstructing missing information from the surrounding context, the model captures dependencies across modalities and time, improving the stability and generality of the shared encoder representation.

Formally, let $x_t$ denote the original patch representation at time index $t$, and $\hat{x}_t = P(h_t)$ the corresponding reconstruction obtained by applying the projection layer $P(\cdot)$ to the encoder output $h_t$.
The objective minimises the mean-squared error (MSE) over the artificially masked tokens:

\begin{equation}
\mathcal{L}_{\mathrm{rec}} = \frac{1}{|M|} \sum_{t \in M} (x_t - \hat{x}_t)^2,
\end{equation}

where $M$ denotes the set of artificially masked positions. 
True missing values are excluded from both the input and the loss computation. 
Attention masking ensures that visible tokens cannot attend to missing inputs, while masked tokens may attend to all observed context to enable reconstruction.

\subsubsection{Forecast}

For the forecast task, a dedicated token summarizes the contextual information to predict future CGM values.
Two complementary heads, i.e., a linear output from the forecast token $X$, are used: a \textit{deterministic head} trained with MSE and a \textit{probabilistic head} trained with Gaussian negative log-likelihood (NLL).
The \textit{deterministic head} outputs point estimates of future CGM values and is trained using the MSE loss:

\begin{equation}
\mathcal{L}_{\mathrm{det}} = \frac{1}{H}\sum_{\tau=1}^{H} (y_{t+\tau} - \hat{y}_{t+\tau})^2,
\end{equation}
where \(H\) denotes the prediction horizon and \(\hat{y}_{t+\tau}\) the predicted CGM value at offset \(\tau\). Only valid future values (non-missing data) are included in the loss computation.

To capture the inherent uncertainty in physiological processes and sensor noise, the \textit{probabilistic head} predicts both the mean \(\mu_{t+\tau}\) and variance \(\sigma_{t+\tau}^2\) for each future time step. It is trained using the Gaussian NLL:

\begin{equation}
\mathcal{L}_{\mathrm{prob}} = \frac{1}{H}\sum_{\tau=1}^{H}
\left[
\frac{(y_{t+\tau}-\mu_{t+\tau})^2}{2\sigma_{t+\tau}^2}
+\frac{1}{2}\log\sigma_{t+\tau}^2
\right].
\end{equation}

\subsubsection{Alarm Generation}

Two specialized \textit{alarm tokens} predict the likelihood of an impending hypo- or hyperglycaemic event within the next hour.
Each token attends to the full encoded context and outputs a scalar logit that is mapped through a sigmoid activation to yield a probability $p_t^{(a)} \in [0,1]$, where $a \in \{\text{hypo}, \text{hyper}\}$.
Both heads are trained using a binary cross-entropy loss:

\begin{equation}
\mathcal{L}_\text{alarm}^{(a)} = -z_t^{(a)}\log p_t^{(a)} - (1 - z_t^{(a)})\log (1 - p_t^{(a)}),
\end{equation}

where $z_t^{(a)}$ is a soft event label derived from future CGM readings.
To construct $z_t^{(a)}$, we evaluate the next $H_a = 12$ future CGM values (corresponding to one hour ahead). 
For each event type $a$, per-step exceedances are defined as
\begin{align}
e^{(\text{hypo})}_{t+\tau} = \mathbf{1}[y_{t+\tau} < 70], \\
e^{(\text{hyper})}_{t+\tau} = \mathbf{1}[y_{t+\tau} > 180].
\end{align}
A sustained event is considered present if any run of three consecutive exceedances occurs within the prediction window:
\begin{equation}
R_t^{(a)} = \max_{\tau=1,\dots,H_a-2} \prod_{k=0}^{2} e^{(a)}_{t+\tau+k}.
\end{equation}
If $R_t^{(a)} = 1$, indicating a sustained excursion beyond the threshold, we set $z_t^{(a)} = 1$. Otherwise, the target is defined as the proportion of steps within the horizon that exceed the threshold:
\begin{equation}
\label{eq:alarm_target}
z_t^{(a)} = \frac{1}{H_a}\sum_{\tau=1}^{H_a} e^{(a)}_{t+\tau}.
\end{equation}

This soft labelling strategy serves two purposes: 1) it prioritises clinically meaningful, sustained excursions while still capturing short-lived events, and 2) it provides a more calibrated learning signal by reflecting the likelihood of an event rather than forcing a binary label in ambiguous cases. 
This encourages the model to produce more reliable probability estimates, particularly near decision boundaries.


\subsubsection{Overall Objective}
The total training objective combines the reconstruction, deterministic forecast, probabilistic forecast, and alarm losses:
\begin{align}
\mathcal{L} &=
\lambda_\text{rec}\mathcal{L}_\text{rec}
+ \lambda_\text{det}\mathcal{L}_\text{det}
+ \lambda_\text{prob}\mathcal{L}_\text{prob} \nonumber\\
&\quad
+ \lambda_\text{hyper}\mathcal{L}_\text{alarm}^{(\text{hyper})}
+ \lambda_\text{hypo}\mathcal{L}_\text{alarm}^{(\text{hypo})},
\end{align}
where $\lambda_\text{rec}$, $\lambda_\text{det}$, $\lambda_\text{prob}$, $\lambda_\text{hyper}$, and $\lambda_\text{hypo}$ are task-specific weighting factors. 
All heads are trained jointly, but the gradient from the probabilistic (uncertainty) loss is detached at the encoder interface:

\begin{align}
\nabla_{\theta_\text{enc}} \mathcal{L} &=
\lambda_\text{rec}\nabla_{\theta_\text{enc}}\mathcal{L}_\text{rec}
+ \lambda_\text{det}\nabla_{\theta_\text{enc}}\mathcal{L}_\text{det} \nonumber\\
&\quad
+ \lambda_\text{hyper}\nabla_{\theta_\text{enc}}\mathcal{L}_\text{alarm}^{(\text{hyper})}
+ \lambda_\text{hypo}\nabla_{\theta_\text{enc}}\mathcal{L}_\text{alarm}^{(\text{hypo})},
\end{align}


This design choice reflects the different scale of the uncertainty objective and the shared token representation between the probabilistic and deterministic forecast heads.
Detaching the uncertainty loss prevents it from dominating encoder updates while allowing the uncertainty head to indirectly benefit from encoder representations shaped by reconstruction, deterministic forecasting, and alarm objectives.

\subsection{Training Procedure} \label{sec: training_procedure}
The proposed MT-UCT model was trained using mini-batches of 32 sequences, each spanning 2,304 time steps (approximately eight days at 5-minute sampling).
Each batch included the corresponding demographic and clinical embeddings, which were appended to the time-series tokens together with the task-specific tokens (forecast, hypo-, and hyperglycaemia) as specified in \Cref{sec:Multi-task training objectives}.

Optimisation employed separate Adam optimisers for the encoder and each projection head (reconstruction, deterministic forecast, probabilistic forecast, hypo- and hyperglycaemia alarms).
All optimizers used the same base learning rate ($1\times10^{-5}$) and weight decay ($1\times10^{-4}$), with cosine-annealing schedules, linear warm-up (3\% of the first cycle), and restarts every 20\% of the training span.
Lambda values $\lambda$ were set to 1 by default, providing same weight to all tasks.
Learning rates were updated every 2,500 iterations and monitored alongside training losses. 
Training proceeded for up to 100 epochs. 
The best checkpoint was restored for evaluation. 
True missing values were excluded from all objectives.

\section{Datasets}
\label{sec:datasets}
\input{tables/dataset_table}
\Cref{tab:dataset_table} summarises the 12 datasets used in this study, namely OhioT1DM \cite{marling_ohiot1dm_nodate}, Broll \cite{broll_interpreting_2021}, Colas \cite{colas_detrended_2019}, Dubosson \cite{dubosson_open_2018}, Hall \cite{hall_glucotypes_2018}, Weinstock \cite{weinstock_risk_2016}, Tidepool SAP \cite{neinstein_case_2015}, Tidepool HCL \cite{neinstein_case_2015}, T1DEXI \cite{riddell_examining_2023}, AI4FoodDB \cite{romero-tapiador_ai4fooddb_2023}, ShanghaiT1D \cite{zhao_chinese_2023}, and ShanghaiT2D \cite{zhao_chinese_2023}. 
In terms of population, the collection is dominated by T1D cohorts, including OhioT1DM, Dubosson, Weinstock, Tidepool SAP, Tidepool HCL, T1DEXI, and ShanghaiT1D, whereas Broll and ShanghaiT2D represent T2D cohorts.
In addition, Colas includes non-diabetic and T2D participants, Hall includes non-diabetic, T2D, and prediabetic participants, and AI4FoodDB comprises an overweight cohort. 
The datasets also vary markedly in scale and duration, ranging from 5 subjects in Broll to 497 subjects in T1DEXI, and from approximately 2 mean days of data per subject in Broll and Colas to 458 days in Tidepool SAP, with OhioT1DM and Weinstock also providing comparatively long recordings of 56 days per subject. 
Regarding feature availability, OhioT1DM, Tidepool SAP, and T1DEXI offer the richest input sets, including CGM, bolus insulin, CHO, age, sex, BMI, treatment, and diabetes type.
Tidepool HCL includes CGM, bolus insulin, age, sex, BMI, treatment, and diabetes type.
The remaining datasets primarily contain CGM together with demographic and clinical variables, including age, sex, BMI, and, in most cases, treatment and diabetes type. 
The collection further spans multiple CGM systems, including Medtronic Enlite, Dexcom G4, MiniMed iPro, MiniMed iPro2, Dexcom G6, Freestyle Libre 2, and Freestyle Libre, with the Tidepool cohorts using mixed crowdsourced devices.
Importantly, the datasets also exhibit substantial heterogeneity in glycaemic control, with mean time in range varying from 52.15\% in Weinstock to 98.24\% in AI4FoodDB, mean blood glucose ranging from 100.61 mg/dL in AI4FoodDB to 171.64 mg/dL in Weinstock, and TAR from 0.19\% in AI4FoodDB to 39.95\% in Weinstock; similarly, Tidepool HCL shows more favourable glucose control than Tidepool SAP, with higher TIR and lower TAR. 
Overall, the variation in population composition, sample size, recording duration, device type, available covariates, and glycaemic control makes this dataset collection a heterogeneous benchmark for model evaluation across diverse settings.
A more detailed per-dataset description is available in Appendix \Cref{appendix:dataset}. 




\subsection{Standardization of datasets}
In this work, we focus on the most commonly reported variables: CGM data, insulin administration, and CHO intake.
In addition, most datasets include demographic and clinical metadata such as age, sex, BMI, diabetes type, and treatment information, although the availability of these fields differs across studies. 
To enable consistent processing and analysis, we developed a common data model and mapped the corresponding fields from each dataset into this unified structure.
This ensures that both behavioural inputs and contextual covariates can be integrated seamlessly.
\Cref{sec:methods} describes how these fields are incorporated into the architecture and how the model handles incomplete data.

\section{Experiments}
To evaluate the MT-UCT model, we conduct a comprehensive experimental analysis designed to assess five key aspects of the methodology: (i) the ability to leverage long-term historical context, (ii) effective integration of covariates, (iii) the contribution of demographic and clinical metadata, (iv) general forecasting performance across diverse populations and recording conditions, and (v) event-level performance for early hypo- and hyperglycaemia detection.
For all the experiments, both the proposed MT-UCT model and the LSTM baselines were trained as single, general models across all datasets. 
For evaluation, all models were assessed only on segments where at least the final 2 hours of input data were available, irrespective of the training context length.
Forecasting performance is quantified using standard regression metrics, namely RMSE and mean absolute error (MAE). 
To capture clinical relevance, continuous glucose-error grid analysis (CG-EGA) was selected as the primary clinical evaluation metric \cite{kovatchev2004evaluating}. 
CG-EGA categorizes each prediction, within the hypoglycaemic, euglycaemic, and hyperglycaemic regions, as an Accurate Prediction (AP), a Benign Error (BE), or an Erroneous Prediction (EP). 
APs indicate clinically appropriate predictions, BEs reflect errors without significant clinical impact, and EPs represent potentially dangerous, including life-threatening, mispredictions. 
Therefore, clinical acceptability requires a model to maximize the AP rate while minimizing the EP rate.
Event-level alarm performance is evaluated separately using precision, recall, detection time, and daily false alarm rate.

\subsection{Historical Context Length} \label{sec:context_length}

\subsubsection{Objective}
The objective of this experiment is to evaluate how historical context length influences forecasting performance and whether the proposed UCT can effectively exploit long-term dependencies in real-world data.

\subsubsection{Experimental Setup}
This experiment is evaluated on the \textit{Tidepool SAP} dataset, which contains the longest continuous recordings from free-living individuals.
We compare our MT-UCT with an LSTM trained as a general model across all datasets, and evaluate both under varying training context lengths for prediction horizons in \{30, 60, 120\} minutes:
\begin{itemize}
    \item MT-UCT: Training procedure in \Cref{sec: training_procedure}
    \item LSTM: LSTM with different context length based on the experiment (i.e., 6 hours, 1 day, 3 days, and 8 days), a hidden dimension of 512, five LSTM layers, and a first dense layer dimension of 512, using a learning rate of 1e-5 and batch size of 32.
\end{itemize}

\input{tables/historical_context}

\subsubsection{Results}
\Cref{tab:historical_context} shows that a longer historical context substantially improves forecasting performance. 
For the MT-UCT, increasing context from 6 hours to 8 days reduces RMSE from 33.21 to 30.67 mg/dL at 60 minutes and from 46.83 to 42.46 mg/dL at 120 minutes, demonstrating that extended history provides a meaningful predictive signal.
However, this benefit is architecture-dependent.
While the MT-UCT consistently improves with longer context, the LSTM shows almost no gain (e.g., 34.92 vs. 34.83 mg/dL at 60 minutes), indicating that simply providing more data is insufficient unless the model can effectively leverage long-range dependencies.

\begin{figure*}[tb]
    \centering
    \begin{subfigure}[b]{0.48\linewidth}
        \centering
        \includegraphics[width=\linewidth]{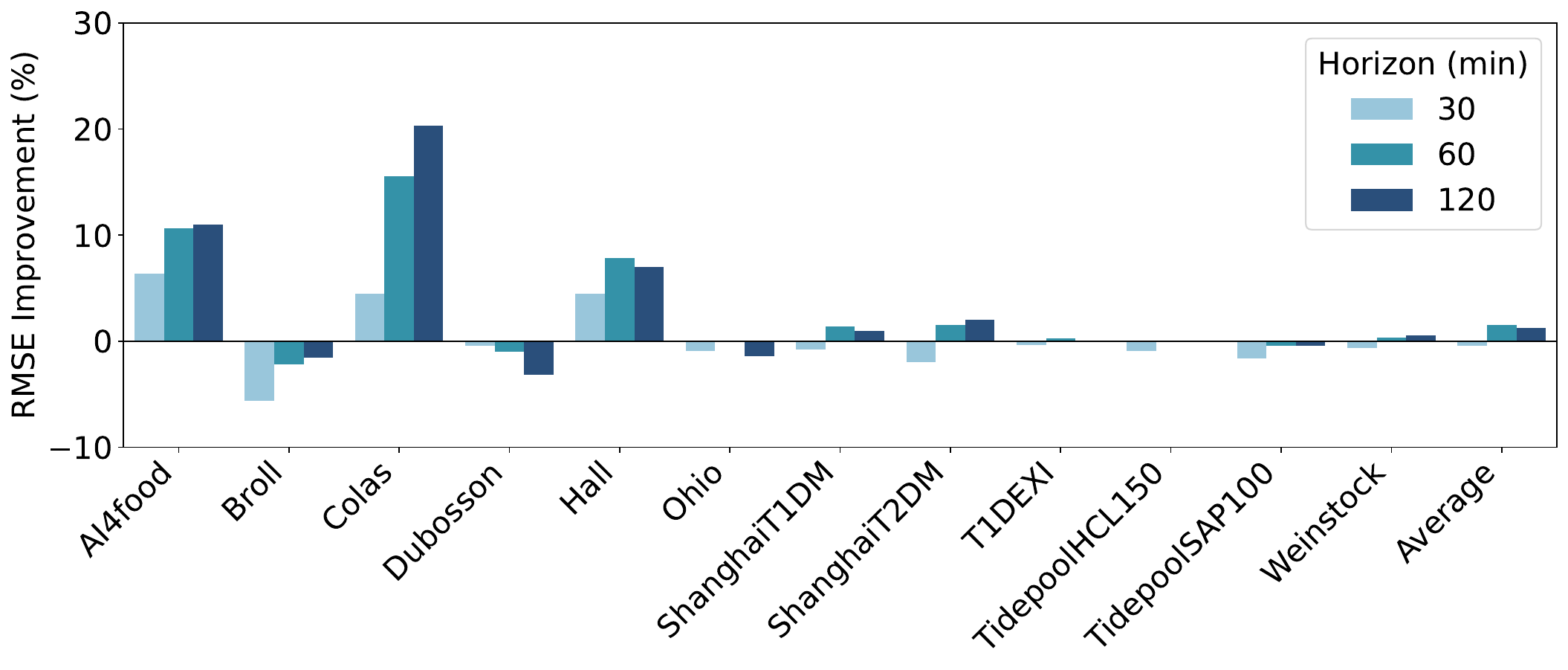}
        \caption{Relative RMSE improvement (\%) when adding demographic and clinical metadata tokens to the MT-UCT, relative to the same model trained without metadata, using the formula $(RMSE_{w/o} - RMSE_{w/})/RMSE_{w/o} \cdot 100$}
    \end{subfigure}%
    \hfill
    \begin{subfigure}[b]{0.48\linewidth}
        \centering
        \includegraphics[width=\linewidth]{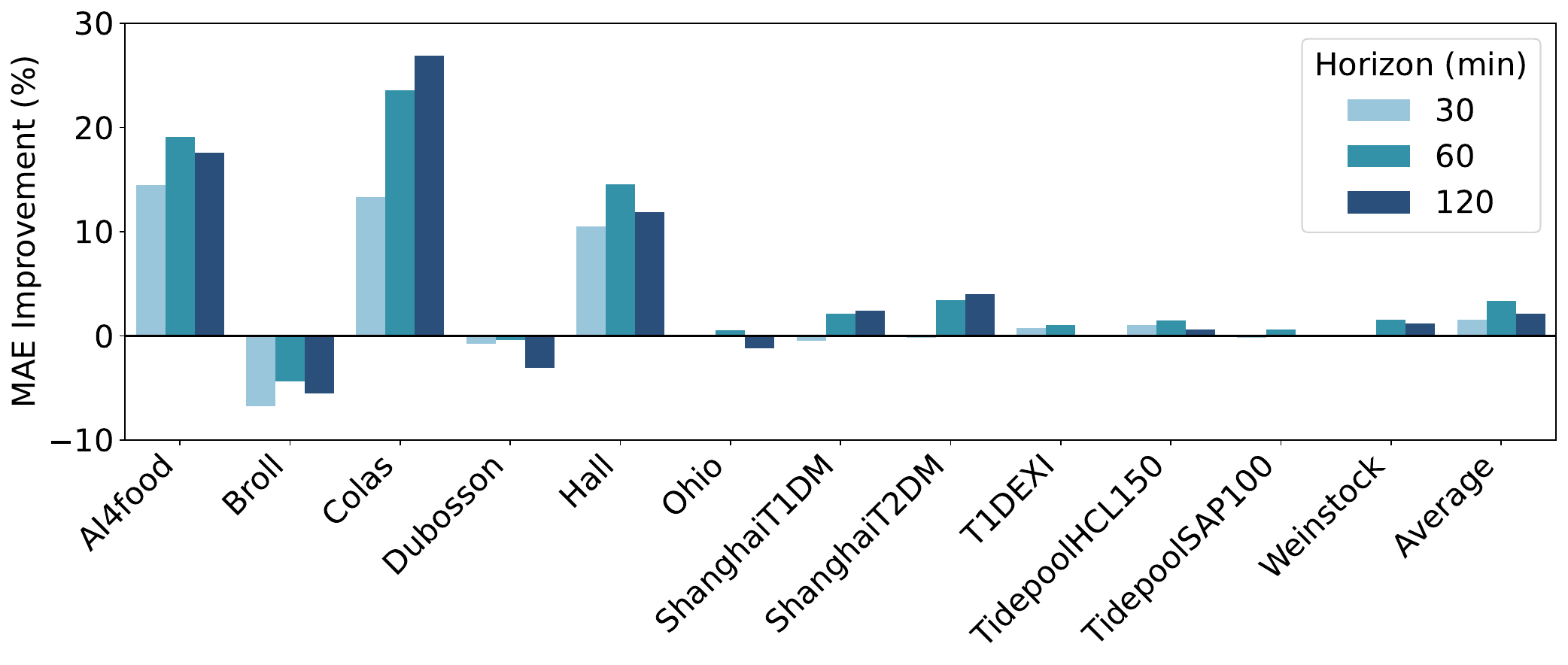}
        \caption{Relative MAE improvement (\%) when adding demographic and clinical metadata tokens to the MT-UCT, relative to the same model trained without metadata, using the formula $(MAE_{w/o} - MAE_{w/})/MAE_{w/o} \cdot 100$}
    \end{subfigure}
    \caption{Effect of demographic and clinical data on generalization across heterogeneous cohorts. Bars report the percentage change in RMSE/MAE achieved by augmenting the MT-UCT with demographic and clinical tokens compared to an otherwise identical model without metadata (8-days context window). Positive values indicate reduced error with metadata.}
    \label{fig:metadata}
\end{figure*}

\subsection{Covariates}
\subsubsection{Objective}
In practical deployment, input data is often incomplete, e.g., meals or bolus insulin doses may go unrecorded. 
However, when available, such exogenous inputs should improve forecasting performance if the model can meaningfully integrate them.
This experiment, therefore, evaluates the model’s ability to effectively exploit these covariates when they are present.
The goal is to determine whether measurable gains are achieved when possibly informative exogenous features are available.

\subsubsection{Experimental Setup}
To evaluate the covariate integration, we perform a controlled ablation study on the \textit{Tidepool SAP}.
We systematically disable one or both of the CHO and bolus insulin input channels at inference time, simulating scenarios in which users fail to log meals or insulin doses.
The models used for this experiment are the same as in \Cref{sec:context_length}, trained with a context length of 8 days.

\input{tables/feature_subsets}

\subsubsection{Results}
Feature ablations reveal a clear hierarchy for MT-UCT (\Cref{tab:feature_subset}). 
Specifically, using BG and bolus insulin (BG+BI) substantially improves over BG-only and BG and CHO (BG+CHO) at all horizons: at 30 minutes, RMSE drops from 19.92 (BG) and 19.56 (BG+CHO) to 19.29 (BG+BI); at 60 minutes, from 32.24 and 31.36 to 30.74; and at 120 minutes, from 44.14 and 44.46 to 42.52. 
The corresponding MAE reductions follow the same pattern. 
Moreover, BG+BI performs essentially as well as using all covariates: the differences are small across horizons (e.g., at 60 minutes, 30.74 vs.\ 30.67 RMSE; at 120 minutes, 42.52 vs.\ 42.46 RMSE), indicating that adding CHO provides only marginal incremental value once BI is available.

Across all feature settings, MT-UCT also achieves markedly lower error than the LSTM baseline, showing its effectiveness at integrating informative covariates. 
MT-UCT has lower RMSE in every case (e.g., at 60 minutes: 30.67-32.24 for MT-UCT vs.\ 34.83-35.04 for LSTM; at 120 minutes: 42.46-44.14 vs.\ 47.84-48.09), and lower MAE in all settings. 

Collectively, MT-UCT consistently outperforms the LSTM across horizons and input configurations, supporting its ability to integrate informative exogenous covariates when available.


\subsection{Demographic and Clinical Data}
\subsubsection{Objective}
This experiment assesses whether incorporating demographic and clinical metadata, such as age, biological sex, BMI, diabetes type, and insulin treatment, improves model performance across diverse populations.
Specifically, we assess its impact on generalization in heterogeneous cohorts with varying glycaemic profiles, demographics, and treatment regimens.

\subsubsection{Experimental Setup}
We compare the proposed MT-UCT model trained with metadata to the same model trained without metadata across all three prediction horizons, using an 8-days context window. 
The evaluation is performed on the datasets described in \Cref{sec:datasets} and summarized in \Cref{tab:dataset_table}. 
These datasets include individuals with T1D and T2D, prediabetes, non-diabetic, and overweight status, and represent a range of individual's demographics and treatment regimens.
For the evaluation we compute the relative improvement for RMSE and MAE per dataset and prediction horizon in percentage.

\subsubsection{Results}
Including demographic and clinical metadata leads to heterogeneous performance changes across datasets and prediction horizons (\Cref{fig:metadata}). 
The largest improvements are observed in \textit{Colas}, \textit{AI4FoodDB}, and \textit{Hall}, which primarily consist of non-diabetic, prediabetic, overweight, or mixed metabolic populations.
These groups are relatively underrepresented compared to the predominantly T1D and T2D cohorts in the collection of all the training datasets.
The gains in these datasets suggest that metadata helps the model better contextualize individuals whose glycaemic dynamics differ from the dominant diabetes populations.
Overall, these results indicate that when training on diverse populations, incorporating clinical tokens is particularly beneficial for under-represented subgroups, as it provides additional context that improves generalization.

\subsection{Blood Glucose Prediction}
\subsubsection{Objective}
In this experiment, we evaluate the raw forecasting performance of the MT-UCT against commonly used baselines across 12 datasets.
The goal is to assess generalization across diverse populations, glycaemic profiles, recording durations, and input configurations.

\subsubsection{Experiment Setup}
We evaluate the MT-UCT on the datasets described in \Cref{sec:datasets} and summarised in \Cref{tab:dataset_table}. 
We compare our model against three baseline approaches: a standard LSTM implementation, a simple linear regression model, and Chronos \cite{ansari2024chronos}, a pre-trained foundation model for time series forecasting.
The LSTM serves as a representative DL baseline, as prior studies have shown only modest performance differences across architectures for BG forecasting \cite{sergazinov2023glucobench,de_bois_glyfe_2022,xie_benchmarking_2020,prendin_forecasting_2021,tena_ensemble_2021}.
Chronos serves as a zero-shot baseline, representing the performance achievable by a general-purpose pre-trained model without any task-specific training.
Furthermore, previous work has shown that Chronos scored the best zero-shot results for blood glucose forecasting among different pre-trained foundation models \cite{mahmoudi2026diabllm}.  
The baselines are defined as follows:
\begin{itemize}
    \item Best LSTM after hyperparameter search: We conducted a grid hyperparameter (HP) search over input context length between 2 and 8 hours, as is common in prior work, learning rate in \{1e-3, 1e-4, 1e-5\}, batch size (32), input window size in \{48, 72, 96\} steps, hidden dimension in \{128, 256, 512\}, number of LSTM layers (3–5), and first dense layer dimension in \{128, 256, 512\}.
    The configuration with the lowest validation loss was selected and used as the baseline model.
    \item Linear Regression: Trained separately for each dataset using a context length of 2 hours, as its limited expressive capacity makes a single global model across heterogeneous datasets too restrictive, while longer windows mainly add correlated lag features without increasing representational power.
    \item Chronos-T5-Base \cite{ansari2024chronos}: A pre-trained probabilistic time-series forecasting model built on the T5 encoder--decoder architecture \cite{raffel2020t5}. Chronos applies a scaling-and-quantization scheme that maps real-valued observations into a fixed vocabulary of discrete bins, casting time-series forecasting as a token-prediction task. The model is used zero-shot without any training or fine-tuning on the glucose datasets. It receives a univariate context window of historical CGM readings, with pipeline sentinel values replaced by NaN (handled natively by skipping during tokenization), and the final point forecast is taken as the median over 20 sampled trajectories. This follows the evaluation protocol of Mahmoudi et~al.~\cite{mahmoudi2026diabllm}.
\end{itemize}

\input{tables/forecasting_performance}

\subsubsection{Results}
\input{tables/cg_ega_PH30_table}

\Cref{tab:results-table} reports forecasting accuracy across datasets and horizons. 
As expected, RMSE and MAE increase with forecast horizon for all models, reflecting the greater difficulty of long-range predictions. 
The MT-UCT consistently achieves the lowest errors across most datasets, particularly at 60–120 minutes. 
Notably, the zero-shot Chronos baseline is consistently outperformed by all task-specific models, including the simple linear regression, across all datasets and horizons, underscoring that general-purpose pre-trained models, despite their scale, do not substitute for domain-specific training in glucose forecasting.
On long-duration datasets such as \textit{Tidepool SAP} (458 days/subject), \textit{Weinstock} (56 days/subject), \textit{OhioT1DM} (56 days/subject), and \textit{T1DEXI} (27 days/subject), the MT-UCT outperforms all the baselines. 
In contrast, on short-duration datasets such as \textit{Broll} (2 days/subject) and \textit{Colas} (2 days/subject), performance differences between models are smaller, especially at 30 minutes. 
Linear regression and LSTM remain competitive in these settings, sometimes achieving the lowest MAE at the shortest horizon.

The presence of exogenous inputs also influences performance.
Datasets that include bolus insulin and CHO intake (\textit{OhioT1DM}, \textit{Tidepool SAP}, \textit{T1DEXI}) show a clearer separation between our MT-UCT and baseline models, particularly at longer horizons.
In datasets without such inputs (\textit{AI4Food}, \textit{Colas}, \textit{Hall}, \textit{Weinstock}), the gap narrows at 30 minutes, and local baselines often remain competitive.

Across populations, T1D cohorts with more variability and lower time in range (e.g., \textit{Weinstock}, \textit{Dubosson}) show higher errors for all models, while T2D and mixed cohorts with high time in range (e.g., \textit{AI4Food}, \textit{Colas}, and \textit{Hall} yield lower errors. 
Closed-loop users (\textit{Tidepool HCL}) have lower overall errors than open-loop users (\textit{Tidepool SAP}), consistent with their higher time in range and lower variability. 
Gender-based and demographic subgroup analyses show no systematic differences beyond what can be explained by dataset composition.

\Cref{tab:aggregated-cgega-horizon-6} reports the CG-EGA analysis for the 30-minutes prediction horizon and shows that MT-UCT provides the most favourable average performance in the TBR, with the highest Accurate Predictions (AP) rate and a substantially lower Erroneous Predictions (EP) rate than the LSTM baseline. 
However, the hypoglycaemic results should be interpreted in the context of the underlying event prevalence, since several datasets contain very few below-range samples, as reflected in their small TBR percentages. 
In particular, datasets such as \textit{Broll}, \textit{AI4FoodDB}, \textit{OhioT1DM}, \textit{ShanghaiT2D}, and \textit{Tidepool SAP} have limited hypoglycaemic representation (TBR $< 3\%$), which can make the CG-EGA percentages unstable and lead to large EP values when only a small number of hypoglycaemic predictions are misclassified. 
This effect is especially evident in \textit{Broll}, where all models show 100\% EP in hypoglycaemia, likely reflecting the extremely low TBR rather than an holistic estimate of model performance. 
Despite this imbalance, MT-UCT substantially reduces hypoglycaemic EP compared with the LSTM baseline and achieves the lowest average hypoglycaemic EP, although linear regression remains competitive in several individual cohorts.
In the TIR and TAR regions, MT-UCT remains competitive with the baselines, with all models showing substantially lower EP rates than in hypoglycaemia. 
The corresponding CG-EGA results for the longer 60- and 120-minutes prediction horizons are provided in \Cref{tab:aggregated-cgega-horizon-12} and \Cref{tab:aggregated-cgega-horizon-24}, respectively.

\subsection{Statistical Analysis for Blood Glucose Prediction}
\subsubsection{Objective}
To formally assess whether the observed performance differences are statistically significant, we apply non-parametric statistical tests following the recommendations of Dem\v{s}ar~\cite{demsar2006statistical}.

\subsubsection{Methodology}
We aggregate each model's RMSE and MAE by averaging across all three prediction horizons for each dataset, yielding a single performance value per model--dataset pair.
This produces a matrix of 12 datasets $\times$ 4 models.
We then apply two complementary statistical tests:
\begin{itemize}
    \item \textbf{Friedman test}~\cite{friedman1937use}: A non-parametric repeated-measures test that ranks models within each dataset and evaluates whether the rank distributions differ significantly from the null hypothesis that all models perform equally.
    \item \textbf{Pairwise sign test}: For each pair of models, we count the number of datasets on which one model achieves a lower error. A two-sided binomial test then assesses whether the observed win ratio deviates significantly from chance (50\%).
\end{itemize}

\subsubsection{Results}

\input{tables/statistical_summary}

\Cref{tab:statistical_summary} reports the average RMSE, MAE, and mean rank across all 12 datasets.
MT-UCT achieves the lowest average error on both metrics (RMSE: 28.96\,mg/dL, MAE: 21.73\,mg/dL) and the best average rank (1.00 for RMSE, 1.17 for MAE), indicating that it ranks first on every dataset for RMSE and nearly so for MAE.
The Friedman test confirms that the performance differences across models are statistically significant for both RMSE ($\chi^2 = 27.90$, $p < 0.001$) and MAE ($\chi^2 = 25.70$, $p < 0.001$), rejecting the null hypothesis that all models perform equally.

\input{tables/pairwise_sign_test}

\Cref{tab:pairwise_sign_test} presents the pairwise sign test results.
MT-UCT achieves the lowest RMSE on all 12 datasets against every baseline ($p < 0.01$ in all cases), demonstrating statistically significant superiority.
The Best HP LSTM significantly outperforms Chronos (10--2, $p = 0.039$) but is not statistically distinguishable from linear regression (8--4, $p = 0.39$), consistent with the narrow gap in their average ranks.
Chronos is significantly worse than all task-specific models.
These results provide formal statistical evidence that the MT-UCT's performance advantage is robust and not attributable to chance variation across datasets.

\subsection{Alarm System}
\input{tables/alarm_lstm_comparison}
\subsubsection{Objective}
The aim of this experiment is to evaluate the model’s ability to directly predict upcoming hypo- and hyperglycaemic events. 

\subsubsection{Experiment Setup}
For each prediction window, the model outputs the probability of entering a hypo- or hyperglycaemic state, allowing for early detection of critical events. 
To evaluate the model’s ability to anticipate these events, we define a set of alarm-generation rules inspired by the methodology in \cite{daskalaki_early_2013}. 
An alarm is triggered if:
\begin{itemize}
    \item The current glucose value is within the normoglycaemic range (to avoid redundant alerts during ongoing hypo- or hyperglycaemic events).
    \item An event is predicted to occur within the pre-defined time window of 60 minutes.
    \item The predicted event has not already been flagged in a previous time step (to avoid repeated alerts for the same anticipated event).
\end{itemize}

 To assess the performance of the alarm system, we adopt the following definitions:
\begin{itemize}
    \item \textbf{Event Definition}: A hypoglycaemic event is defined as glucose levels falling below 70 mg/dL for at least 15 minutes, and a hyperglycaemic event as levels rising above 180 mg/dL for at least two consecutive measurements.
    This duration filter minimises the influence of short-lived sensor fluctuations and measurement noise.
    \item \textbf{Correct Warning}: A warning is considered correct if it occurs within a pre-defined time window of 60 minutes prior to the onset of a verified event. This window accounts for clinical actionability and is critical for distinguishing true positives from false alarms.
    \item \textbf{Event Recall}: The proportion of true events that are successfully preceded by at least one valid warning within the 60-minute window. This captures the system’s sensitivity at the event level.
    \item \textbf{Event Precision}: The proportion of issued warnings that can be matched to a true event within 60 minutes after the alarm. This metric penalises unnecessary alarms and reflects the specificity of the alarm system.
    \item \textbf{Event Detection Time}: For correct warnings, this metric records the time difference between the issued alarm and the actual onset of the event.
    \item \textbf{Daily False Alarms}: Warnings that could not be matched to any real event within 60 minutes following their issuance.
\end{itemize}

To contextualize the performance of the dedicated task heads for detecting hyper- and hypoglycaemic events, we compare their outputs with events obtained by thresholding the glucose forecasts from the best baseline model (Best HP LSTM) on the \textit{Tidepool SAP} dataset.
The event thresholding procedure follows the same definition used to construct the targets for optimizing the alarm heads (Eq.~\ref{eq:alarm_target}).
Specifically, an event is considered present if at least three consecutive predicted glucose values within the 60-minutes prediction window exceed (for hyperglycaemia) or fall below (for hypoglycaemia) the corresponding clinical threshold.


\subsubsection{Results}
\Cref{tab:alarm_lstm_comparison} shows that explicit optimisation for event detection yields substantial gains over thresholding point forecasts, particularly for hypoglycaemia. 
The LSTM baseline almost entirely fails to detect hypoglycaemic events, achieving only 3.08\% recall despite moderate precision (24.38\%), indicating that hypoglycaemic excursions are rarely anticipated in advance. 
In contrast, the MT-UCT trained with alarm supervision achieves 84.1\% hypoglycaemia recall and 70.31\% precision, with a mean detection time of 12.87 minutes and fewer than 0.32 false alarms per day. 
Even when alarms are generated by thresholding MT-UCT forecasts, hypoglycaemia recall increases dramatically to 78.0\%, confirming that multi-objective training already biases the shared representation toward greater sensitivity in low-glucose regimes.

For hyperglycaemia, all models perform relatively well, reflecting the longer duration and higher amplitude of these events. 
Nevertheless, alarm tokens still provide measurable benefits, increasing recall from 90.5\% (thresholded MT-UCT) to 94.3\% while reducing daily false alarms from 0.43 to 0.36. 
Together, these findings suggest that regression-based objectives alone are sufficient for detecting pronounced hyperglycaemic excursions, but are known to be inadequate for hypoglycaemia. 
By jointly optimising regression and event-level losses, the MT-UCT becomes more responsive in clinically critical regions, thereby improving both alarm performance and forecast sensitivity where underestimation carries the highest risk.

\section{Discussion}
The results suggest that improvements in BG forecasting may depend less on designing increasingly complex architectures and more on enabling models to operate effectively under real-world data conditions.
In this work, the MT-UCT architecture focuses on three aspects that are often underrepresented in prior approaches: long temporal context, heterogeneous inputs, and prediction of hypo- or hyperglycaemic events.

A central observation is that forecasting performance benefits from extended historical context when the model can effectively utilise it. 
Beyond capturing physiological processes such as delayed insulin action, meal absorption, and circadian variation, longer histories may provide examples of an individual’s baseline glucose, variability, daily rhythms, and typical responses to insulin and CHO intake. Historical context may therefore act as an implicit source of personalisation, helping the model interpret the current trajectory in relation to previous patterns from the same user.

The experiments also highlight the importance of designing models that remain stable under incomplete inputs.
In practical use, behavioural data such as meals or insulin entries are frequently missing or inconsistently recorded.
The results indicate that incorporating such covariates can improve predictions when available, while the proposed tokenisation strategy allows the model to maintain stable performance when they are absent.

Incorporating demographic and clinical metadata further supports generalisation across heterogeneous populations.
These variables appear most beneficial when the training data include diverse cohorts with different glycaemic characteristics, suggesting that contextual patient information can help the model interpret glucose dynamics more appropriately across individuals.

Explicitly modelling event-level objectives alongside regression improves the detection of clinically critical states, particularly hypoglycaemia.
This indicates that regression-based training alone may be insufficient for capturing rare but clinically important events, and that multi-task objectives can help align model behaviour with practical clinical goals.

Beyond RMSE and MAE, the CG-EGA results emphasise the clinical relevance of the predictions by distinguishing benign deviations from potentially dangerous errors across hypo-, eu-, and hyperglycaemic ranges.
This is particularly important in hypoglycaemia, where erroneous predictions may have immediate safety implications.
However, these results should be interpreted in light of event prevalence, since hypoglycaemic samples were rare in several datasets and therefore more sensitive to small numbers of misclassified predictions.

Nevertheless, limitations should be considered when interpreting these findings. 
First, the model does not incorporate physical activity, sleep, stress, heart rate, or other contextual variables that may influence glucose dynamics. 
This was due to the limited and inconsistent availability of these variables across the public datasets rather than an inherent restriction of the proposed architecture.
The tokenisation framework is extensible and could incorporate additional modalities when they are reliably available.
Second, computational efficiency and deployment optimisation were not the primary focus of this study. 
We prioritised evaluating whether long-context, heterogeneous tokenisation and multi-task learning improve forecasting and event detection under real-world data conditions.
Nevertheless, the use of long historical context and transformer-based attention may increase memory and computational requirements compared with simpler models. 

Finally, while retrospective results across diverse cohorts are encouraging, an important next step is prospective evaluation in a clinical trial setting.
Although the proposed approach demonstrated robust performance across multiple independent datasets, retrospective validation cannot fully capture the complexity of real-world deployment. 
Therefore, prospective external validation is required to assess generalizability, clinical utility, safety, and user acceptance under routine conditions.  
Such studies should assess not only forecasting accuracy but also clinical utility and safety when predictions and alarm probabilities are integrated into real workflows.
Relevant endpoints include actionable lead time, false-alarm burden (alarm fatigue), and downstream behavioural or treatment effects.

\section{Conclusion}

We introduced a novel paradigm for BG forecasting and alarm generation centered on the effective utilization of long-term historical context, multimodal clinical information, and incomplete real-world data.
Rather than focusing solely on architectural complexity, the proposed approach emphasizes robustness, adaptability, and generalizability across diverse populations and care settings, with MT-UCT representing its methodological instantiation. 
Across multiple public datasets, MT-UCT achieved strong forecasting performance particularly when given sufficient context and improves performance under additions of insulin inputs or longer history, indicating potential for better generalization at inference time. 
The model further supports probabilistic early-warning alarms for hypo- and hyperglycaemia, enabling actionable risk-aware decisions with controlled false-alarm rates. 
Taken together, these results suggest that context-aware, missingness-tolerant, and clinically oriented modelling is a promising direction for BG forecasting in real-world diabetes management.
Future prospective studies are needed to evaluate clinical utility, safety, and deployment feasibility in real-world workflows.

\appendices
\section{Datasets}\label{appendix:dataset}
\subsection{OhioT1DM}
The OhioT1DM dataset \cite{marling_ohiot1dm_nodate} is designed to promote research in BG level prediction for individuals with T1D. It contains eight weeks of data for 12 participants, including CGM, insulin doses, physiological sensor data, and self-reported life events (such as meals, exercise, sleep, and stress). 
Data collection involved insulin pumps (Medtronic 530G or 630G) and two types of fitness bands: Basis Peak and Empatica Embrace. The dataset includes information about insulin delivery (bolus and basal), self-reported CHO intake, and physiological metrics like heart rate and skin temperature. The dataset also includes demographic information for each participant, such as gender and age range. 

\subsection{Broll}
The dataset reported by Broll et al. \cite{broll_interpreting_2021} consists of CGM recordings from 5 individuals with T2D collected using Dexcom G4 sensors. 
Each participant contributes approximately 2 days of data, resulting in a small, short-duration dataset. 
In addition to CGM measurements, basic demographic and clinical information, including age, sex, BMI, treatment modality, and diabetes type, is provided. 

\subsection{Colas}
The dataset introduced by Colas et al. \cite{colas_detrended_2019} comprises CGM data from 208 participants, including non-diabetic individuals and individuals with or at risk of T2D. 
Data were collected using the MiniMed iPro device, with approximately 2 days of recordings per subject. The dataset includes CGM measurements alongside demographic and clinical variables such as age, sex, BMI, treatment, and diabetes classification. 

\subsection{Dubosson}
The dataset released by Dubosson et al. \cite{dubosson_open_2018} contains CGM recordings from 9 individuals with T1D collected using the MiniMed iPro2 device. 
Each participant contributes approximately 4 days of CGM data, along with demographic and clinical metadata. 
The dataset forms part of a broader open data collection effort targeting free-living glucose dynamics.

\subsection{Hall}
The dataset presented by Hall et al. \cite{hall_glucotypes_2018} consists of CGM recordings from 57 participants spanning non-diabetic individuals, individuals with prediabetes, and individuals with T2D. 
Data were collected using Dexcom G4 sensors over an average duration of approximately 12 days per subject. 
In addition to CGM measurements, the dataset includes demographic and anthropometric information.

\subsection{Weinstock}
The dataset by Weinstock et al. \cite{weinstock_risk_2016} comprises CGM data from 200 individuals with T1D collected using Dexcom G4 sensors. 
Each participant contributes approximately 56 days of CGM recordings, making this one of the longer-duration publicly available CGM datasets. 
The dataset includes CGM measurements and demographic and clinical variables, and is well suited for analyses of long-term glycaemic patterns and variability in insulin-treated populations.

\subsection{Tidepool}
 The Tidepool dataset \cite{neinstein_case_2015} includes CGM and insulin pump data from 250 individuals with T1D using either Sensor-Augmented Pump Therapy (SAP, \textit{n=100}) or Hybrid Closed-Loop systems (HCL, \textit{n=150}). 
 The dataset comprises information on insulin settings, basal/bolus rates, CHO entries, BG alerts, and 5-minutes interval CGM readings, along with participant demographics (age, gender, diabetes duration). 
 The dataset totals over 101,874 CGM days and is derived from donors to the Tidepool Big Data Donation Project, making it one of the largest and most detailed available datasets for BG forecasting research.

\subsection{T1DEXI}
The T1DEXI dataset \cite{riddell_examining_2023} includes comprehensive, time-aligned CGM data from a four-week study involving 497 individuals with T1D. 
Participants regularly performed aerobic (\textit{n}=162), resistance (\textit{n}=170), or interval (\textit{n}=165) exercise and logged dietary intake via a smartphone app. 
The dataset also includes insulin dosing, genetic data, and physiological measurements (heart rate, accelerometer), representing one of the largest multimodal datasets available for glucose prediction research.

\subsection{AI4FoodDB}
The AI4FoodDB dataset \cite{romero-tapiador_ai4fooddb_2023} contains comprehensive data collected during a one-month nutritional intervention for 100 overweight or obese participants. 
It integrates clinical, lifestyle, and digital measures aimed at advancing personalised e-Health approaches. 
CGM data were collected over two weeks using Freestyle Libre 2 sensors, providing glucose readings every 15 minutes. 

\subsection{ShanghaiT1DM and ShanghaiT2DM}
These datasets \cite{zhao_chinese_2023} include real-world data from 112 individuals with diabetes in Shanghai, China—12 with T1D and 100 with T2D. 
They provide CGM data spanning 3 to 14 days per participant, along with clinical characteristics, laboratory results, medication records, and daily dietary information. 

\section{Experiments}
\subsection{Forecasting}
\begin{figure*}[tb]
    \centering
    \includegraphics[width=\linewidth]{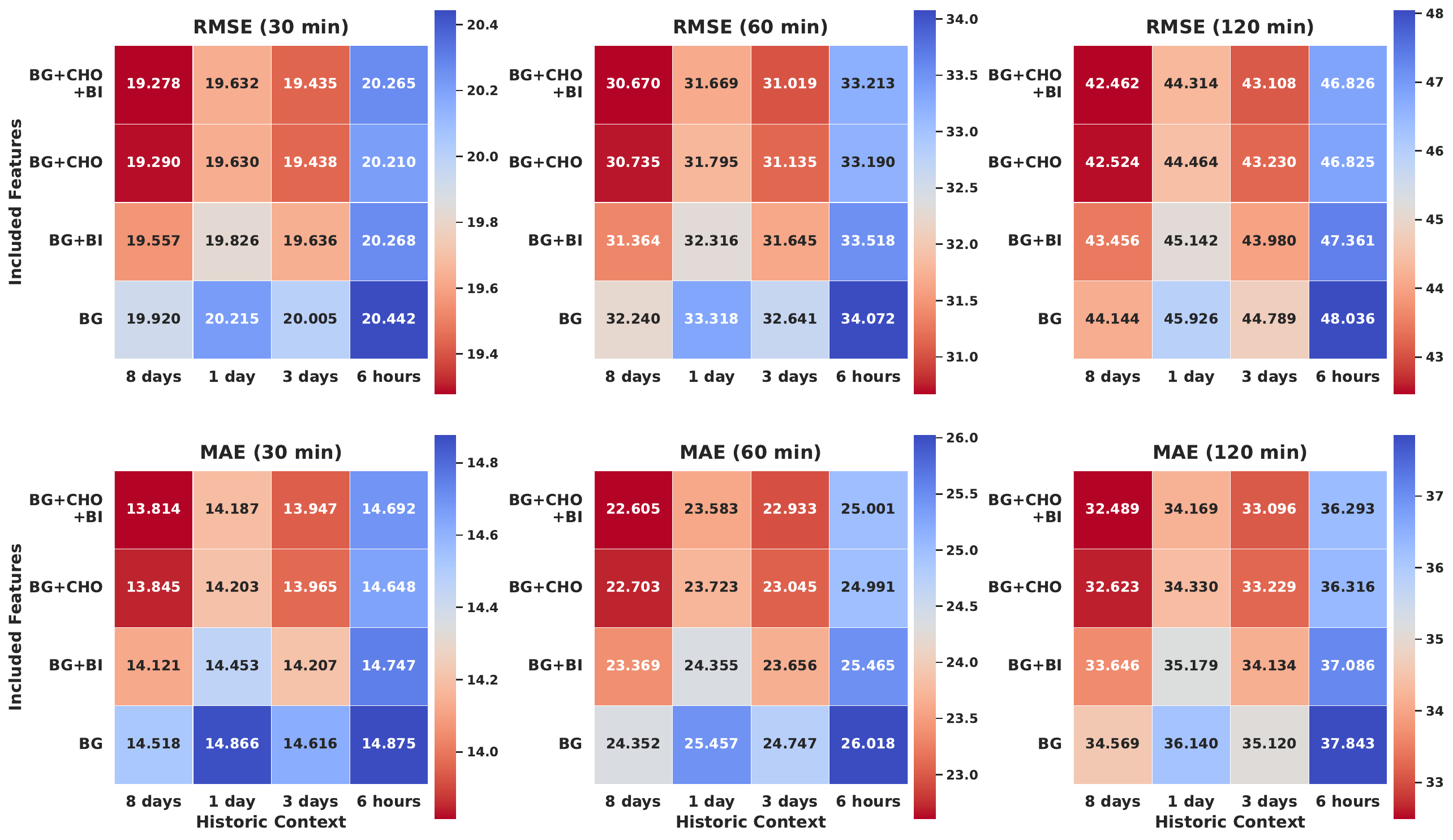}
    \caption{Joint ablation of historical context length and covariate availability on \textit{Tidepool SAP}.
    Heatmaps report MT-UCT forecasting error (top: RMSE, bottom: MAE; mg/dL) at prediction horizons of 30, 60, and 120 minutes for different training context lengths (6~hours, 1~day, 3~days, 8~days) and input feature subsets (BG, BG+CHO, BG+BI, BG+CHO+BI). Lower values indicate better performance.}
    \label{fig:appendix_context_covariates}
\end{figure*}

\Cref{fig:appendix_context_covariates} complements the main ablation experiments on (i) historical context length and (ii) missing covariates by visualising their combined effect on \textit{Tidepool SAP}, the cohort with the longest continuous free-living recordings used in this study.
Consistent with the context-length analysis (\Cref{tab:historical_context}), forecasting error decreases as the available history increases, with the largest gains appearing at longer horizons (60-120 minutes), indicating that MT-UCT can effectively exploit long-range dependencies when provided multi-days context. 
In line with the covariate ablation study (\Cref{tab:feature_subset}), including bolus insulin generally yields the most informative improvement over BG inputs, while CHO-only additions tend to provide smaller gains and can be redundant once bolus information is available—an observation aligned with the conclusion that insulin is the dominant exogenous signal in \textit{Tidepool SAP}. 
Importantly, performance remains stable across reduced-input settings, reflecting the model’s missingness-aware design and the UCT tokenisation choices, which together support robust inference under incomplete and heterogeneous inputs. 

\input{tables/cg_ega_PH60_table}
\input{tables/cg_ega_PH120_table}

\subsection{Alarm System}

From \Cref{tab:alarm_table}, we can see that the alarm system shows a clear trade-off between recall, precision, and lead time across thresholds.
At low thresholds (0.2–0.35), recall is high (\>85\% for both conditions) and warnings occur early (\(\approx\)18–25 minutes before onset), but daily false alarms exceed 0.6–1 per condition.
At intermediate thresholds (\(\approx\)0.5), hyperglycaemia detection remains very strong (94\% recall, 84\% precision), hypoglycaemia coverage is good (84\% recall, 70\% precision), and lead times remain clinically useful (\(\approx\)12–13 minutes), while false alarms drop to ~0.3/day.
At higher thresholds (0.65–0.8), precision improves further and false alarms become rare ($<$0.25/day), but hypoglycaemia recall decreases markedly (to ~66\% at 0.65 and ~35\% at 0.8), with lead times shortening to under 8 minutes.
The results indicate that the alarm tokens provide reliable, probabilistic early warnings with tunable trade-offs.
A threshold around 0.5 offers a good balance between coverage, timeliness, and false-alarm burden, while lower thresholds prioritise safety through earlier detection, and higher thresholds reduce nuisance alarms at the cost of missed hypoglycaemia. Hyperglycaemic events are more consistently captured across thresholds, whereas hypoglycaemia requires more permissive settings to avoid under-detection. 
Overall, the system enables flexible and user-aware alerting, with thresholds adaptable to individual risk profiles and preferences.

\input{tables/alarm_table}

\section*{References}

\bibliography{main}
\bibliographystyle{plain}

\section*{Acknowledgment}

This work was generously supported by the Stiftung Sanitas within the framework of the Sanitas Diabetes Technologie 2.0 project, and the European Commission and the Swiss Confederation-State Secretariat for Education, Research and Innovation (SERI) within the project 101057730 Mobile Artificial Intelligence Solution for Diabetes Adaptive Care (MELISSA). The authors gratefully acknowledge this support, which made possible the development and evaluation of the proposed model.
This publication is based on research using data from Jaeb Center for Health Research Foundation that have been made available through Vivli, Inc. Vivli has not contributed to or approved, and is not in any way responsible for, the contents of this publication.

\end{document}

%% file: tables/dataset_table.tex
\begin{table*}[tb]
    \centering
    \begin{tabular}{|c|c|c|c|c|c|c|c|}
    \toprule
        \multirow{3}{*}{\textbf{Dataset}}& \multirow{3}{*}{\textbf{Population}} & \multirow{3}{*}{\textbf{CGM}} & \multirow{3}{*}{\textbf{Used Data-fields}} & \multirow{3}{*}{\textbf{\# Subjects}} & \multirow{2}{*}{\textbf{$\sim$ Mean Days of data}} & \textbf{\% TIR} ([70,180]) & \multirow{2}{*}{\textbf{Mean BG}}\\
        & & & & &  & \textbf{\% TBR} ($<$ 70) &  \\
        & & & &  & (per subject) & \% \textbf{TAR} ($>$ 180) & (Std)\\
    \midrule
        \textit{OhioT1DM} & T1D & Medtronic Enlite & CGM, Bol, CHO, & 12 & 56 & 62.98 & 163.37 \\
        & & & Age, Sex, BMI, & & & 1.92 & (56.21)\\
        & & & Tx, Type & & & 35.10 & \\
        \midrule
        \textit{Broll} & T2D & Dexcom G4 & CGM, Age, Sex & 5 & 2 & 70.78 & 159.75 \\
        & & & BMI, Tx, Type & & & 0.12 & (55.43) \\
        & & & & & & 29.09 & \\
        \midrule
        \textit{Colas} & Non-Diabetic, & MiniMed iPro & CGM, Age, Sex & 208 & 2 & 95.61 & 102.14 \\
        & T2D & & BMI, Tx, Type & & & 3.79 & (21.88) \\
        & & & & & & 0.59 & \\
        \midrule
        \textit{Dubosson} & T1D & MiniMed iPro2 & CGM, Age, Sex, & 9 & 4 & 56.84 & 165.91 \\
        & & & BMI, Tx, Type & & & 7.37 & (75.01) \\
        & & & & & & 35.78 & \\
        \midrule
        \textit{Hall} & Non-Diabetic, & Dexcom G4 & CGM, Age, Sex, & 57 & 12 & 95.06 & 101.99 \\
        & T2D, & & BMI, Tx, Type & & & 4.10 & (23.22) \\
        & Prediabetes & & & & & 0.83 & \\
        \midrule
        \textit{Weinstock} & T1D & Dexcom G4 & CGM, Age, Sex, & 200 & 56 & 52.15 & 171.64 \\
        & & & BMI, Tx, Type & & & 7.89 & (81.67) \\
        & & & & & & 39.95 & \\
        \midrule
        \textit{Tidepool SAP} & T1D & Mix & CGM, Bol, CHO, & 100 & 458 & 62.64 & 164.81 \\
        & & (Crowdsourced) & Age, Sex, BMI, & & & 2.27 & (64.99) \\
        & & & Tx, Type & & & 35.08 & \\
        \midrule
        \textit{Tidepool HCL} & T1D & Mix & CGM, Bol, Age, Sex & 150 & 30 & 76.42 & 140.87 \\
        & & (Crowdsourced) & BMI, Tx, Type & & & 3.60 & (54.59) \\
        & & & & & & 19.97 & \\
        \midrule
        \textit{T1DEXI} & T1D & Dexcom G6 & CGM, Bol, CHO & 497 &  27 & 74.57 & 146.27 \\
        & & & Age, Sex, BMI & & & 3.07 & (56.34) \\
        & & & Tx, Type & & & 22.34 & \\
        \midrule
        \textit{AI4FoodDB} & Overweight & Freestyle Libre 2 & CGM, Age, Sex, & 100 & 14 & 98.24 & 100.61 \\
        & & & BMI, Type & & & 1.55 & (17.68) \\
        & & & & & & 0.19 & \\
        \midrule
        \textit{ShanghaiT1D} & T1D & Freestyle Libre & CGM, Age, Sex, & 12 & 11 & 53.53 & 164.74 \\
        & & & BMI, Tx, Type & & & 7.67 & (72.17) \\
        & & & & & & 38.79 & \\
        \midrule
        \textit{ShanghaiT2D} & T2D & Freestyle Libre & CGM, Age, Sex, & 100 & 11 & 78.70 & 140.15 \\
        & & & BMI, Tx, Type & & & 2.37 & (50.88) \\
        & & & & & & 18.93 & \\
    \bottomrule
    \end{tabular}
    \caption{\textbf{Overview of publicly available datasets used.}
    The table summarizes key characteristics of the datasets, including the dataset name, study reference, target population (e.g., type 1 diabetes-T1D, type 2 diabetes-T2D, prediabetes, non-diabetic, or overweight), CGM device used, available data fields (e.g., CGM, bolus insulin [Bol], carbohydrate intake [CHO], age, sex, BMI, treatment [Tx], diabetes type), number of subjects, average days of data per subject, and glycaemic outcomes. 
    Outcomes include mean percentage of time in range (TIR, 70–180 mg/dL), time below range (TBR, $<$70 mg/dL), time above range (TAR, $>$180 mg/dL), and mean blood glucose (BG) with standard deviation. The datasets span diverse populations and CGM devices, with sample sizes ranging from 5 to nearly 500 participants and data collection periods varying from 2 to 458 days per subject. 
    Reported glycaemic outcomes highlight heterogeneity across cohorts, with mean time-in-range values spanning 52.15\% (\textit{Weinstock} to 98.24\% (\textit{AI4Food} overweight cohort).}
    \label{tab:dataset_table}
\end{table*}

%% file: tables/historical_context.tex
\begin{table}[tb]
\begin{tabular}{c|c|cc|cc}
\toprule
\multirow{2}{*}{\textbf{Horizon} (min)} & \multirow{2}{*}{\textbf{Context}} & \multicolumn{2}{c|}{\textbf{MT-UCT}} & \multicolumn{2}{c}{\textbf{LSTM}} \\ 
\multicolumn{1}{c|}{\textbf{}}        & \textbf{}        & {RMSE}        & {MAE}       & {RMSE}    & {MAE}   \\ 
\midrule
\multirow{4}{*}{30}  &  \textbf{6 hours}  & 20.27               & 14.69             & 21.15           & 15.38         \\
                                      & \textbf{1 day}   & 19.63               & 14.19             & 21.01           & 15.27         \\
                                      &  \textbf{3 days} & 19.44               & 13.95             & 21.02           & 15.26         \\ 
                                      &  \textbf{8 days} & 19.28               & 13.81            & 21.17           & 15.48         \\ 
\midrule
\multirow{4}{*}{60}       & \textbf{6 hours}   & 33.21               & 25.00             & 34.92           & 25.97         \\
                                      & \textbf{1 day}   & 31.67               & 23.58             & 34.62           & 25.69         \\
                                      & \textbf{3 days}  & 31.02              & 22.93             & 34.63           & 25.69        \\ 
                                      & \textbf{8 days}  & 30.67              & 22.60             & 34.83           & 25.97         \\ 
\midrule
\multirow{4}{*}{120}      & \textbf{6 hours}   & 46.83               & 36.29             & 49.49           & 37.82         \\
                                      & \textbf{1 day}   & 44.31               & 34.17             & 48.47           & 36.81         \\
                                      & \textbf{3 days}  & 43.11               & 33.10             & 48.67           & 37.01         \\
                                      & \textbf{8 days}  & 42.46               & 32.49             & 47.96           & 36.37         \\
\bottomrule
\end{tabular}
\caption[caption]{Performance at different historical contexts for MT-UCT and LSTM on Tidepool SAP100 dataset.
The MT-UCT consistently improves with longer context, while the LSTM shows almost no gain.}
\label{tab:historical_context}
\end{table}

%% file: tables/feature_subsets.tex
\begin{table}[tb]
\begin{tabular}{c|c|cc|cc}
\toprule
\multirow{2}{*}{\textbf{Horizon} (min)}  & \multirow{2}{*}{\textbf{Covariates}} & \multicolumn{2}{c|}{\textbf{MT-UCT}} & \multicolumn{2}{c}{\textbf{LSTM}} \\
\multicolumn{1}{c|}{\textbf{}}         & \textbf{}        & {RMSE}        & {MAE}       & {RMSE}    & {MAE}   \\
\midrule
\multirow{4}{*}{30}           & \textbf{BG}   & 19.92               & 14.52             & 21.29           & 15.53         \\
                                       & \textbf{BG+CHO}   & 19.56               & 14.12             & 21.21           & 15.49         \\
                                       & \textbf{BG+BI}  & 19.29               & 13.85             & 21.25           & 15.53         \\
                                       & \textbf{BG+CHO+BI}  & 19.28               & 13.81             & 21.17           & 15.48         \\
\midrule
\multirow{4}{*}{60}       & \textbf{BG}   & 32.24               & 24.35             & 35.04           & 26.07         \\
                                       & \textbf{BG+CHO}   & 31.36               & 23.37             & 34.86           & 25.94         \\
                                       & \textbf{BG+BI}  & 30.74               & 22.70             & 34.99           & 26.09         \\ 
                                       & \textbf{BG+CHO+BI}  & 30.67               & 22.61             & 34.83           & 25.97         \\ 
\midrule
\multirow{4}{*}{120}     & \textbf{BG}   & 44.14             & 34.57             & 47.96           & 36.37         \\
                                       & \textbf{BG+CHO}   & 43.45               & 33.65             & 47.84           & 36.31         \\
                                       & \textbf{BG+BI}  & 42.52               & 32.62             & 48.09           & 36.46         \\ 
                                       & \textbf{BG+CHO+BI}  & 42.46               & 32.49             & 47.96           & 36.37         \\ 
\bottomrule
\end{tabular}
\caption[caption]{Performance with different covariate subsets for MT-UCT and LSTM on Tidepool SAP dataset.
Carbohydrate is abbreviated as CHO and bolus insulin as BI.
MT-UCT leverages bolus insulin effectively, supporting its ability to integrate informative exogenous covariates when available.}
\label{tab:feature_subset}
\end{table}

%% file: tables/forecasting_performance.tex
\begin{table}[tb]
    \centering
    \renewcommand{\arraystretch}{1.0}
    \resizebox{0.48\textwidth}{!}{
    \begin{tabular}{c|c|cc|cc|cc|cc}
    \toprule
       \multirow{2}{*}{\textbf{Dataset}} & \textbf{Horizon} & \multicolumn{2}{|c|}{\textbf{MT-UCT}} & \multicolumn{2}{|c|}{\textbf{Best HP LSTM}} & \multicolumn{2}{|c|}{\textbf{LinReg}} & \multicolumn{2}{|c}{\textbf{Chronos}}  \\
        & (min) & RMSE & MAE & RMSE & MAE & RMSE & MAE & RMSE & MAE\\
        \midrule
        & 30 & \underline{\textcolor{blue}{10.58}} & \underline{\textcolor{blue}{7.28}} & 11.51 & 8.96 & \textbf{\textcolor{red}{10.33}} & \textbf{\textcolor{red}{7.05}} & 12.86 & 8.64\\
        \textit{AI4Food} & 60 & \textbf{\textcolor{red}{13.84}} & \textbf{\textcolor{red}{9.87}} & 15.08 & 10.96 & \underline{\textcolor{blue}{14.81}} & \underline{\textcolor{blue}{10.59}} & 17.12 & 11.87\\
        & 120 & \textbf{\textcolor{red}{14.72}} & \textbf{\textcolor{red}{10.83}} & 17.91 & 14.23 & \underline{\textcolor{blue}{16.20}} & \underline{\textcolor{blue}{12.12}} & 20.10 & 14.37\\
        \midrule
        & 30 & \underline{\textcolor{blue}{24.61}} & \underline{\textcolor{blue}{16.38}} & \textbf{\textcolor{red}{24.36}} & \textbf{\textcolor{red}{15.43}} & 26.50 & 17.95 & 28.87 & 19.39\\
        \textit{Broll} & 60 & \textbf{\textcolor{red}{41.83}} & \underline{\textcolor{blue}{30.37}} & \underline{\textcolor{blue}{43.46}} & \textbf{\textcolor{red}{29.59}} & 45.62 & 32.50 & 52.61 & 38.84\\
        & 120 & \textbf{\textcolor{red}{57.01}} & \textbf{\textcolor{red}{45.38}} & \underline{\textcolor{blue}{61.71}} & \underline{\textcolor{blue}{46.55}} & 63.68 & 48.88 & 73.84 & 57.56\\
        \midrule
        & 30 & \textbf{\textcolor{red}{8.99}} & \underline{\textcolor{blue}{6.45}} & 9.87 & 7.92 & \underline{\textcolor{blue}{9.09}} & \textbf{\textcolor{red}{5.99}} & 10.12 & 7.05\\
        \textit{Colas} & 60 &\textbf{\textcolor{red}{14.13}} & \underline{\textcolor{blue}{10.56}} & 15.63 & 12.02 & \underline{\textcolor{blue}{14.58}} & \textbf{\textcolor{red}{10.43}} & 16.17 & 11.62\\
        & 120 & \underline{\textcolor{blue}{17.80}} & \underline{\textcolor{blue}{13.85}} & 22.87 & 19.31 & \textbf{\textcolor{red}{17.65}} & \textbf{\textcolor{red}{13.34}} & 21.01 & 15.75\\
        \midrule
        & 30 & \underline{\textcolor{blue}{18.92}} & \underline{\textcolor{blue}{15.05}} & 20.63 & 16.66 & \textbf{\textcolor{red}{17.99}} & \textbf{\textcolor{red}{13.69}} & 21.49 & 16.43\\
        \textit{Dubosson} & 60 & \textbf{\textcolor{red}{36.09}} & \textbf{\textcolor{red}{28.93}} & \underline{\textcolor{blue}{36.37}} & 29.14 & 39.16 & \underline{\textcolor{blue}{29.01}} & 40.06 & 31.31\\
        & 120 & \underline{\textcolor{blue}{52.89}} & \underline{\textcolor{blue}{44.81}} & \textbf{\textcolor{red}{51.60}} & \textbf{\textcolor{red}{43.23}} & 71.02 & 49.24 & 59.01 & 47.56\\
        \midrule
        & 30 & \textbf{\textcolor{red}{14.43}} & \textbf{\textcolor{red}{10.09}} & 16.39 & 12.45 & \underline{\textcolor{blue}{14.43}} & \underline{\textcolor{blue}{10.20}} & 16.02 & 11.06\\
        \textit{Hall} & 60 & \textbf{\textcolor{red}{18.12}}& \textbf{\textcolor{red}{13.20}} & 21.85 & 16.56 & \underline{\textcolor{blue}{18.26}} & \underline{\textcolor{blue}{13.37}} & 20.73 & 14.76\\
        & 120 & \underline{\textcolor{blue}{20.37}} & \underline{\textcolor{blue}{15.52}} & 28.29 & 23.25 & \textbf{\textcolor{red}{20.31}} & \textbf{\textcolor{red}{15.37}} & 25.36 & 18.62\\
        \midrule
        & 30 & \textbf{\textcolor{red}{18.46}} & \textbf{\textcolor{red}{12.95}} & \underline{\textcolor{blue}{18.90}} & \underline{\textcolor{blue}{13.73}} & 20.06 & 14.58 & 21.74 & 15.47\\
        \textit{OhioT1DM} & 60 & \textbf{\textcolor{red}{30.45}} & \textbf{\textcolor{red}{22.17}} & \underline{\textcolor{blue}{31.21}} & \underline{\textcolor{blue}{23.13}} & 33.94 & 25.78 & 38.69 & 28.68\\
        & 120 & \textbf{\textcolor{red}{44.68}} & \textbf{\textcolor{red}{34.22}} & \underline{\textcolor{blue}{46.66}} & 3\underline{\textcolor{blue}{6.27}} & 49.55 & 39.15 & 56.74 & 43.31\\
        \midrule
        & 30 & \underline{\textcolor{blue}{16.22}} & \underline{\textcolor{blue}{11.94}} & 17.58 & 13.53 & \textbf{\textcolor{red}{14.76}} & \textbf{\textcolor{red}{10.71}} & 20.80 & 15.29\\
        \textit{ShanghaiT1D} & 60 & \textbf{\textcolor{red}{31.89}} & \textbf{\textcolor{red}{24.48}} & 33.67 & 25.88 & \underline{\textcolor{blue}{32.57}} & \underline{\textcolor{blue}{24.63}} & 42.01 & 32.13\\
        & 120 & \textbf{\textcolor{red}{51.04}} & \textbf{\textcolor{red}{39.64}} & \underline{\textcolor{blue}{54.85}} & \underline{\textcolor{blue}{42.41}} & 56.13 & 43.52 & 64.76 & 50.21\\
        \midrule
        & 30 & \underline{\textcolor{blue}{12.28}} & \underline{\textcolor{blue}{8.86}} & 13.36 & 9.82 & \textbf{\textcolor{red}{11.69}} & \textbf{\textcolor{red}{8.30}} & 15.25 & 10.58\\
        \textit{ShanghaiT2D} & 60 & \textbf{\textcolor{red}{21.37}} & \textbf{\textcolor{red}{15.54}} & 24.19 & \underline{\textcolor{blue}{17.00}} & \underline{\textcolor{blue}{24.13}} & 17.29 & 28.88 & 20.44\\
        & 120 & \textbf{\textcolor{red}{29.78}} & \textbf{\textcolor{red}{22.01}} & \underline{\textcolor{blue}{36.46}} & \underline{\textcolor{blue}{26.73}} & 38.20 & 28.44 & 42.60 & 31.50\\
        \midrule
        & 30 & \textbf{\textcolor{red}{19.49}} & \textbf{\textcolor{red}{13.83}} & \underline{\textcolor{blue}{19.88}} & \underline{\textcolor{blue}{14.49}} & 21.17 & 15.32 & 23.26 & 16.51\\
        \textit{T1DEXI} & 60 & \textbf{\textcolor{red}{30.85}} & \textbf{\textcolor{red}{22.60}} & \underline{\textcolor{blue}{32.27}} & \underline{\textcolor{blue}{23.85}} & 34.83 & 26.16 & 39.73 & 29.29\\
        & 120 & \textbf{\textcolor{red}{42.26}} & \textbf{\textcolor{red}{32.18}} & \underline{\textcolor{blue}{45.47}} & \underline{\textcolor{blue}{34.81}} & 47.94 & 37.10 & 55.79 & 42.31\\
        \midrule
        & 30 & \textbf{\textcolor{red}{19.64}} & \textbf{\textcolor{red}{14.12}} & \underline{\textcolor{blue}{19.94}} & \underline{\textcolor{blue}{14.75}} & 22.02 & 16.06 & 23.84 & 16.98\\
        \textit{Tidepool HCL} & 60 & \textbf{\textcolor{red}{31.33}} & \textbf{\textcolor{red}{23.18}} & \underline{\textcolor{blue}{33.45}} & \underline{\textcolor{blue}{24.20}} & 35.21 & 26.51 & 39.80 & 29.31\\
        & 120 & \textbf{\textcolor{red}{41.29}} & \textbf{\textcolor{red}{31.44}} & \underline{\textcolor{blue}{43.60}} & \underline{\textcolor{blue}{33.56}} & 45.54 & 35.13 & 53.25 & 40.09\\
        \midrule
        & 30 & \textbf{\textcolor{red}{19.28}} & \textbf{\textcolor{red}{13.81}} &  \underline{\textcolor{blue}{19.77}} & \underline{\textcolor{blue}{14.57}} & 21.66 & 15.81 & 23.23 & 16.59\\
        \textit{Tidepool SAP} & 60 & \textbf{\textcolor{red}{30.67}} & \textbf{\textcolor{red}{22.61}} & \underline{\textcolor{blue}{31.95}} & \underline{\textcolor{blue}{23.77}} & 35.11 & 26.51 & 39.67 & 29.29\\
        & 120 & \textbf{\textcolor{red}{42.46}} & \textbf{\textcolor{red}{32.49}} & \underline{\textcolor{blue}{45.41}} & \underline{\textcolor{blue}{34.96}} & 48.51 & 37.84 & 55.90 & 42.35\\
        \midrule
        & 30 & \textbf{\textcolor{red}{32.93}} & \textbf{\textcolor{red}{21.75}} & \underline{\textcolor{blue}{33.10}} & \underline{\textcolor{blue}{22.06}} & 33.87 & 22.46 & 35.18 & 22.09\\
        \textit{Weinstock} & 60 & \textbf{\textcolor{red}{47.83}} & \underline{\textcolor{blue}{34.63}} & \underline{\textcolor{blue}{48.26}} & \textbf{\textcolor{red}{34.54}} & 49.84 & 36.18 & 54.35 & 37.76\\
        & 120 & \textbf{\textcolor{red}{63.83}} & \textbf{\textcolor{red}{49.40}} & \underline{\textcolor{blue}{65.33}} & \underline{\textcolor{blue}{49.79}} & 66.87 & 51.65 & 75.22 & 55.36\\
        \midrule
        & 30 & \textbf{\textcolor{red}{17.99}} & \textbf{\textcolor{red}{12.71}} & 18.77 & 13.70 & \underline{\textcolor{blue}{18.63}} & \underline{\textcolor{blue}{13.18}} & 21.05 & 14.67\\
        \textit{Average} & 60 & \textbf{\textcolor{red}{29.03}} & \textbf{\textcolor{red}{21.51}} & \underline{\textcolor{blue}{30.53}} & \underline{\textcolor{blue}{22.55}} & 31.50 & 23.25 & 35.82 & 26.28\\
        & 120 & \textbf{\textcolor{red}{39.85}} & \textbf{\textcolor{red}{30.98}} & \underline{\textcolor{blue}{43.35}} & \underline{\textcolor{blue}{33.76}} & 45.13 & 34.31 & 50.30 & 38.25\\
        \bottomrule    \end{tabular}}
    \caption{Forecasting results across datasets and horizons.
    Our MT-UCT consistently achieves the lowest Root Mean Squared Error (RMSE) and Mean Absolute Error (MAE) across most datasets, particularly at 60–120 minutes.
    The \textbf{\textcolor{red}{best}} and \textcolor{blue}{\underline{second-best}} values are highlighted. 
    }
    \label{tab:results-table}
\end{table}

%% file: tables/cg_ega_PH30_table.tex
\begin{table*}[tb]
\centering
\renewcommand{\arraystretch}{0.7}
\setlength{\tabcolsep}{12pt}
\scriptsize
\resizebox{\textwidth}{!}{%
\begin{tabular}{l|l|l|ccc|ccc|ccc}
\toprule
\multirow{3}{*}{\textbf{Dataset}} & {\textbf{\% TIR}} & \multirow{3}{*}{\textbf{Model}} & \multicolumn{3}{c}{\textbf{Time below Range (TBR)}} & \multicolumn{3}{|c}{\textbf{Time in Range (TIR)}} & \multicolumn{3}{|c}{\textbf{Time above Range (TAR)}} \\
 &  \textbf{\% TBR}&  &  &  &  &  &  &  &  \\
 & \textbf{\% TAR}& & AP & BE & EP & AP & BE & EP & AP & BE & EP \\
\midrule
\multirow{3}{*}{\textit{AI4food}} & 98.24 & Best HP LSTM & 28.1 & \textcolor{red}{\textbf{1.5}} & 70.4 & 92.5 & 6.2 & \textcolor{blue}{\underline{1.3}} & \textcolor{red}{\textbf{66.1}} & \textcolor{red}{\textbf{24.1}} & \textcolor{red}{\textbf{9.8}} \\
 & 1.55 & LinReg & \textcolor{blue}{\underline{53.2}} & \textcolor{blue}{\underline{3.6}} & \textcolor{blue}{\underline{43.2}} & \textcolor{blue}{\underline{93.5}} & \textcolor{blue}{\underline{5.4}} & \textcolor{red}{\textbf{1.1}} & \textcolor{blue}{\underline{64.2}} & 25.1 & \textcolor{blue}{\underline{10.6}} \\
 & 0.19 & MT-UCT & \textcolor{red}{\textbf{61.4}} & \textcolor{red}{\textbf{1.5}} & \textcolor{red}{\textbf{37.0}} & \textcolor{red}{\textbf{94.2}} & \textcolor{red}{\textbf{4.5}} & \textcolor{blue}{\underline{1.3}} & 63.7 & \textcolor{blue}{\underline{24.3}} & 12.0 \\
\midrule
\multirow{3}{*}{\textit{Broll}} & 70.78 & Best HP LSTM & \textcolor{red}{\textbf{0.0}} & \textcolor{red}{\textbf{0.0}} & \textcolor{red}{\textbf{100.0}} & \textcolor{red}{\textbf{84.8}} & \textcolor{blue}{\underline{12.4}} & \textcolor{red}{\textbf{2.7}} & 68.8 & 24.3 & \textcolor{blue}{\underline{7.0}} \\
 & 0.12 & LinReg & \textcolor{red}{\textbf{0.0}} & \textcolor{red}{\textbf{0.0}} & \textcolor{red}{\textbf{100.0}} & 83.7 & 13.0 & \textcolor{blue}{\underline{3.3}} & \textcolor{blue}{\underline{70.2}} & \textcolor{red}{\textbf{22.3}} & 7.4 \\
 & 29.09 & MT-UCT & \textcolor{red}{\textbf{0.0}} & \textcolor{red}{\textbf{0.0}} & \textcolor{red}{\textbf{100.0}} & \textcolor{blue}{\underline{84.6}} & \textcolor{red}{\textbf{12.0}} & 3.4 & \textcolor{red}{\textbf{71.0}} & \textcolor{blue}{\underline{22.9}} & \textcolor{red}{\textbf{6.1}} \\
\midrule
\multirow{3}{*}{\textit{Colas}} & 95.61 & Best HP LSTM & 44.4 & \textcolor{blue}{\underline{1.3}} & 54.3 & \textcolor{blue}{\underline{96.5}} & \textcolor{blue}{\underline{3.2}} & \textcolor{blue}{\underline{0.3}} & 81.8 & 15.8 & \textcolor{red}{\textbf{2.4}} \\
 & 3.79 & LinReg & \textcolor{blue}{\underline{84.2}} & 5.2 & \textcolor{red}{\textbf{10.6}} & 93.6 & 6.0 & \textcolor{blue}{\underline{0.3}} & \textcolor{blue}{\underline{86.1}} & \textcolor{blue}{\underline{11.5}} & \textcolor{red}{\textbf{2.4}} \\
 & 0.59 & MT-UCT & \textcolor{red}{\textbf{85.4}} & \textcolor{red}{\textbf{0.0}} & \textcolor{blue}{\underline{14.6}} & \textcolor{red}{\textbf{98.8}} & \textcolor{red}{\textbf{1.0}} & \textcolor{red}{\textbf{0.1}} & \textcolor{red}{\textbf{88.3}} & \textcolor{red}{\textbf{9.3}} & \textcolor{red}{\textbf{2.4}} \\
\midrule
\multirow{3}{*}{\textit{Dubosson}} & 56.84 & Best HP LSTM & 22.0 & \textcolor{blue}{\underline{1.8}} & 76.2 & \textcolor{blue}{\underline{77.0}} & \textcolor{blue}{\underline{14.9}} & \textcolor{blue}{\underline{8.1}} & \textcolor{blue}{\underline{83.5}} & \textcolor{blue}{\underline{13.6}} & \textcolor{blue}{\underline{2.9}} \\
 & 7.37 & LinReg & \textcolor{blue}{\underline{53.7}} & 31.1 & \textcolor{red}{\textbf{15.2}} & 57.1 & 32.9 & 9.9 & 54.3 & 39.9 & 5.8 \\
 & 35.78 & MT-UCT & \textcolor{red}{\textbf{62.9}} & \textcolor{red}{\textbf{1.3}} & \textcolor{blue}{\underline{35.8}} & \textcolor{red}{\textbf{82.8}} & \textcolor{red}{\textbf{11.3}} & \textcolor{red}{\textbf{5.9}} & \textcolor{red}{\textbf{86.0}} & \textcolor{red}{\textbf{11.9}} & \textcolor{red}{\textbf{2.1}} \\
\midrule
\multirow{3}{*}{\textit{Hall}} & 95.06 & Best HP LSTM & 20.8 & \textcolor{red}{\textbf{3.2}} & 76.0 & 83.0 & 13.2 & 3.8 & 57.9 & 29.6 & 12.5 \\
 & 4.10 & LinReg & \textcolor{red}{\textbf{52.1}} & 7.9 & \textcolor{red}{\textbf{39.9}} & \textcolor{red}{\textbf{86.9}} & \textcolor{red}{\textbf{10.2}} & \textcolor{red}{\textbf{2.9}} & \textcolor{red}{\textbf{73.9}} & \textcolor{red}{\textbf{22.5}} & \textcolor{red}{\textbf{3.6}} \\
 & 0.83 & MT-UCT & \textcolor{blue}{\underline{50.3}} & \textcolor{blue}{\underline{5.0}} & \textcolor{blue}{\underline{44.7}} & \textcolor{blue}{\underline{84.9}} & \textcolor{blue}{\underline{11.8}} & \textcolor{blue}{\underline{3.3}} & \textcolor{blue}{\underline{61.4}} & \textcolor{blue}{\underline{27.9}} & \textcolor{blue}{\underline{10.7}} \\
\midrule
\multirow{3}{*}{\textit{OhioT1DM}} & 62.98 & Best HP LSTM & 10.7 & \textcolor{red}{\textbf{1.3}} & 87.9 & 80.9 & 15.1 & 4.0 & 74.0 & 19.9 & 6.1 \\
 & 1.92 & LinReg & \textcolor{blue}{\underline{41.3}} & 5.0 & \textcolor{blue}{\underline{53.7}} & \textcolor{red}{\textbf{84.8}} & \textcolor{red}{\textbf{11.9}} & \textcolor{red}{\textbf{3.3}} & \textcolor{red}{\textbf{79.0}} & \textcolor{red}{\textbf{16.1}} & \textcolor{red}{\textbf{4.9}} \\
 & 35.10 & MT-UCT & \textcolor{red}{\textbf{54.9}} & \textcolor{blue}{\underline{1.8}} & \textcolor{red}{\textbf{43.2}} & \textcolor{blue}{\underline{82.0}} & \textcolor{blue}{\underline{14.2}} & \textcolor{blue}{\underline{3.8}} & \textcolor{blue}{\underline{75.5}} & \textcolor{blue}{\underline{18.8}} & \textcolor{blue}{\underline{5.7}} \\
\midrule
\multirow{3}{*}{\textit{ShanghaiT1DM}} & 53.53 & Best HP LSTM & 20.7 & \textcolor{blue}{\underline{2.4}} & 76.9 & \textcolor{blue}{\underline{86.8}} & \textcolor{blue}{\underline{10.9}} & 2.3 & \textcolor{blue}{\underline{84.5}} & \textcolor{blue}{\underline{13.4}} & 2.0 \\
 & 7.67 & LinReg & \textcolor{red}{\textbf{86.3}} & 10.3 & \textcolor{red}{\textbf{3.4}} & 83.7 & 14.7 & \textcolor{blue}{\underline{1.6}} & 82.2 & 16.0 & \textcolor{blue}{\underline{1.8}} \\
 & 38.79 & MT-UCT & \textcolor{blue}{\underline{78.4}} & \textcolor{red}{\textbf{1.9}} & \textcolor{blue}{\underline{19.7}} & \textcolor{red}{\textbf{88.9}} & \textcolor{red}{\textbf{9.8}} & \textcolor{red}{\textbf{1.3}} & \textcolor{red}{\textbf{89.4}} & \textcolor{red}{\textbf{9.0}} & \textcolor{red}{\textbf{1.6}} \\
\midrule
\multirow{3}{*}{\textit{ShanghaiT2DM}} & 78.70 & Best HP LSTM & 23.6 & \textcolor{red}{\textbf{1.0}} & 75.4 & \textcolor{blue}{\underline{92.2}} & \textcolor{blue}{\underline{6.7}} & \textcolor{red}{\textbf{1.1}} & 78.6 & 18.4 & \textcolor{blue}{\underline{3.0}} \\
 & 2.37 & LinReg & \textcolor{red}{\textbf{72.3}} & 8.6 & \textcolor{red}{\textbf{19.1}} & 88.6 & 9.8 & 1.5 & \textcolor{blue}{\underline{78.8}} & \textcolor{blue}{\underline{18.1}} & \textcolor{blue}{\underline{3.0}} \\
 & 18.93 & MT-UCT & \textcolor{blue}{\underline{63.8}} & \textcolor{blue}{\underline{2.0}} & \textcolor{blue}{\underline{34.2}} & \textcolor{red}{\textbf{93.3}} & \textcolor{red}{\textbf{5.5}} & \textcolor{blue}{\underline{1.2}} & \textcolor{red}{\textbf{83.9}} & \textcolor{red}{\textbf{13.2}} & \textcolor{red}{\textbf{2.9}} \\
\midrule
\multirow{3}{*}{\textit{T1DEXI}} & 74.57 & Best HP LSTM & 8.4 & \textcolor{red}{\textbf{3.2}} & 88.3 & 78.7 & 16.4 & 4.9 & 69.3 & 23.0 & 7.6 \\
 & 3.07 & LinReg & \textcolor{blue}{\underline{27.0}} & 8.7 & \textcolor{blue}{\underline{64.3}} & \textcolor{red}{\textbf{84.9}} & \textcolor{red}{\textbf{11.4}} & \textcolor{red}{\textbf{3.7}} & \textcolor{red}{\textbf{78.6}} & \textcolor{red}{\textbf{15.6}} & \textcolor{red}{\textbf{5.8}} \\
 & 22.34 & MT-UCT & \textcolor{red}{\textbf{41.4}} & \textcolor{blue}{\underline{5.5}} & \textcolor{red}{\textbf{53.2}} & \textcolor{blue}{\underline{79.6}} & \textcolor{blue}{\underline{15.8}} & \textcolor{blue}{\underline{4.6}} & \textcolor{blue}{\underline{71.6}} & \textcolor{blue}{\underline{21.2}} & \textcolor{blue}{\underline{7.2}} \\
\midrule
\multirow{3}{*}{\textit{Tidepool HCL}} & 76.42 & Best HP LSTM & 8.6 & \textcolor{red}{\textbf{2.5}} & 88.9 & 78.4 & 16.7 & 4.9 & 65.8 & 25.9 & 8.3 \\
 & 3.60 & LinReg & \textcolor{blue}{\underline{19.4}} & \textcolor{blue}{\underline{4.2}} & \textcolor{blue}{\underline{76.3}} & \textcolor{red}{\textbf{86.9}} & \textcolor{red}{\textbf{9.4}} & \textcolor{red}{\textbf{3.7}} & \textcolor{red}{\textbf{78.7}} & \textcolor{red}{\textbf{15.0}} & \textcolor{red}{\textbf{6.3}} \\
 & 19.97 & MT-UCT & \textcolor{red}{\textbf{39.7}} & 4.4 & \textcolor{red}{\textbf{56.0}} & \textcolor{blue}{\underline{80.0}} & \textcolor{blue}{\underline{15.5}} & \textcolor{blue}{\underline{4.5}} & \textcolor{blue}{\underline{69.1}} & \textcolor{blue}{\underline{23.1}} & \textcolor{blue}{\underline{7.8}} \\
\midrule
\multirow{3}{*}{\textit{Tidepool SAP}} & 62.64 & Best HP LSTM & 9.1 & \textcolor{red}{\textbf{2.7}} & 88.2 & 78.0 & 17.1 & 5.0 & 69.3 & 23.6 & 7.1 \\
& 2.27 & LinReg & \textcolor{blue}{\underline{19.3}} & \textcolor{blue}{\underline{3.6}} & \textcolor{blue}{\underline{77.1}} & \textcolor{red}{\textbf{87.8}} & \textcolor{red}{\textbf{8.9}} & \textcolor{red}{\textbf{3.3}} & \textcolor{red}{\textbf{82.8}} & \textcolor{red}{\textbf{12.3}} & \textcolor{red}{\textbf{4.9}} \\
 & 35.08 & MT-UCT & \textcolor{red}{\textbf{45.5}} & 4.6 & \textcolor{red}{\textbf{49.8}} & \textcolor{blue}{\underline{79.4}} & \textcolor{blue}{\underline{16.1}} & \textcolor{blue}{\underline{4.5}} & \textcolor{blue}{\underline{72.3}} & \textcolor{blue}{\underline{21.1}} & \textcolor{blue}{\underline{6.6}} \\
\midrule
\multirow{3}{*}{\textit{Weinstock}} & 52.15 & Best HP LSTM & 11.1 & \textcolor{red}{\textbf{3.1}} & 85.8 & \textcolor{blue}{\underline{71.6}} & \textcolor{blue}{\underline{20.6}} & \textcolor{blue}{\underline{7.9}} & \textcolor{blue}{\underline{67.7}} & \textcolor{blue}{\underline{22.2}} & 10.1 \\
 & 7.89 & LinReg & \textcolor{blue}{\underline{34.1}} & \textcolor{blue}{\underline{7.4}} & \textcolor{blue}{\underline{58.5}} & \textcolor{red}{\textbf{78.9}} & \textcolor{red}{\textbf{15.3}} & \textcolor{red}{\textbf{5.8}} & \textcolor{red}{\textbf{74.8}} & \textcolor{red}{\textbf{17.6}} & \textcolor{red}{\textbf{7.7}} \\
 & 39.95 & MT-UCT & \textcolor{red}{\textbf{44.5}} & 8.1 & \textcolor{red}{\textbf{47.4}} & 69.6 & 22.2 & 8.2 & 66.8 & 23.2 & \textcolor{blue}{\underline{10.0}} \\
\midrule
\multirow{3}{*}{\textit{Average}} & 73.13 & Best HP LSTM & 17.3 & \textcolor{red}{\textbf{2.0}} & 80.7 & 83.4 & 12.8 & 3.9 & 72.3 & 21.2 & 6.6 \\
& 3.81 & LinReg & \textcolor{blue}{\underline{45.2}} & 8.0 & \textcolor{blue}{\underline{46.8}} & \textcolor{blue}{\underline{84.2}} & \textcolor{blue}{\underline{12.4}} & \textcolor{red}{\textbf{3.4}} & \textcolor{red}{\textbf{75.3}} & \textcolor{blue}{\underline{19.3}} & \textcolor{red}{\textbf{5.3}} \\
& 23.05 & MT-UCT & \textcolor{red}{\textbf{52.4}} & \textcolor{blue}{\underline{3.0}} & \textcolor{red}{\textbf{44.6}} & \textcolor{red}{\textbf{84.8}} & \textcolor{red}{\textbf{11.6}} & \textcolor{blue}{\underline{3.5}} & \textcolor{blue}{\underline{74.9}} & \textcolor{red}{\textbf{18.8}} & \textcolor{blue}{\underline{6.2}} \\
\bottomrule
\end{tabular}%
}
\caption{Aggregated CG-EGA percentages by model for 30-min prediction horizon. The \textbf{\textcolor{red}{best}} and \textcolor{blue}{\underline{second-best}} values are highlighted. The second column reports the dataset-level glycaemic distributions, with the three values corresponding to time in range (TIR, 70–180 mg/dL), time below range (TBR, $< 70$ mg/dL), and time above range (TAR, $>180$ mg/dL), respectively.
AP denotes Accurate Predictions (higher is better), BE denotes Benign Errors (lower is better), and EP denotes Erroneous Predictions (lower is better).}
\label{tab:aggregated-cgega-horizon-6}
\end{table*}

%% file: tables/statistical_summary.tex
\begin{table}[t]
\centering
\caption{Average forecasting performance and rank across all 12 datasets, computed by first averaging RMSE and MAE over prediction horizons (30, 60, 120\,min) per dataset, then averaging across datasets. Ranks are computed per dataset (lower is better) and averaged. \textbf{\textcolor{red}{Best}} and \textcolor{blue}{\underline{second-best}} are highlighted. The Friedman test rejects the null hypothesis that all models perform equally for both RMSE ($\chi^2{=}27.90$, $p{<}0.001$) and MAE ($\chi^2{=}25.70$, $p{<}0.001$).}
\label{tab:statistical_summary}
\begin{tabular}{l|c|c|c|c}
\toprule
\textbf{Model} & \textbf{RMSE} & \textbf{MAE} & \textbf{Rank (RMSE)} & \textbf{Rank (MAE)} \\
\midrule
MT-UCT              & \textbf{\textcolor{red}{28.96}} & \textbf{\textcolor{red}{21.73}} & \textbf{\textcolor{red}{1.00}} & \textbf{\textcolor{red}{1.17}} \\
Best HP LSTM        & \textcolor{blue}{\underline{30.88}} & \textcolor{blue}{\underline{23.34}} & \textcolor{blue}{\underline{2.50}} & \textcolor{blue}{\underline{2.42}} \\
Linear Regression   & 31.76            & 23.58            & 2.75            & 2.58            \\
Chronos             & 35.73            & 26.40            & 3.75            & 3.83            \\
\bottomrule
\end{tabular}
\end{table}

%% file: tables/pairwise_sign_test.tex
\begin{table}[t]
\centering
\caption{Pairwise sign test results (RMSE). Each cell reports the number of datasets (out of 12) on which the row model achieves lower RMSE than the column model, with the two-sided binomial $p$-value in parentheses. Statistically significant comparisons ($p < 0.05$) are marked with $^{*}$.}
\label{tab:pairwise_sign_test}
\setlength{\tabcolsep}{3pt}
\begin{tabular}{l|cccc}
\toprule
\textbf{Model} & MT-UCT & Best HP LSTM & Lin.\ Reg. & Chronos \\
\midrule
MT-UCT        & ---              & 12--0\,$^{*}$  & 12--0\,$^{*}$  & 12--0\,$^{*}$  \\
              &                  & ($p{<}0.01$)   & ($p{<}0.01$)   & ($p{<}0.01$)   \\[3pt]
Best HP LSTM  & 0--12\,$^{*}$    & ---            & 8--4           & 10--2\,$^{*}$  \\
              & ($p{<}0.01$)     &                & ($p{=}0.39$)   & ($p{=}0.039$)  \\[3pt]
Lin.\ Reg.    & 0--12\,$^{*}$    & 4--8           & ---            & 11--1\,$^{*}$  \\
              & ($p{<}0.01$)     & ($p{=}0.39$)   &                & ($p{<}0.01$)   \\[3pt]
Chronos       & 0--12\,$^{*}$    & 2--10\,$^{*}$  & 1--11\,$^{*}$  & ---            \\
              & ($p{<}0.01$)     & ($p{=}0.039$)  & ($p{<}0.01$)   &                \\
\bottomrule
\end{tabular}
\end{table}

%% file: tables/alarm_lstm_comparison.tex
\begin{table*}[tb]
\centering
\begin{tabular}{c|c|c|c|c|c}
\toprule
\textbf{Model} & \textbf{Condition} & \textbf{Precision} ($\uparrow$) & \textbf{Recall } ($\uparrow$) & \textbf{Detection Time} ($\uparrow$) & \textbf{Daily False Alarms} ($\downarrow$)\\
\midrule
\multirow{2}{*}{\textbf{\begin{tabular}[c]{@{}c@{}}MT-UCT\end{tabular}} (w/ alarm tokens)} & \textbf{hyper}     & \textbf{\textcolor{red}{83.57 (3.80)}}                      & \textbf{\textcolor{red}{94.31 (3.41)}}                      & \textcolor{blue}{\underline{12.48 (3.73)}}                                                          & \textcolor{blue}{\underline{0.36 (0.19)}}                                                           \\
& \textbf{hypo}      & \textcolor{blue}{\underline{70.31 (13.29)}}                     & \textbf{\textcolor{red}{84.10 (16.91)}}                     & \textbf{\textcolor{red}{12.87 (4.48)}}                                                          & 0.31 (0.26)                                                           \\ \midrule
\multirow{2}{*}{\textbf{\begin{tabular}[c]{@{}c@{}}MT-UCT\end{tabular}} (w/ thresholding)}   & \textbf{hyper}     & 81.29 (4.86)                                                   & 90.53 (4.77)                                                   & \textbf{\textcolor{red}{12.83 (4.74)}}                                                           & 0.43 (0.24)                                                            \\
& \textbf{hypo}      & \textbf{\textcolor{red}{77.03 (17.30)}}                        & \textcolor{blue}{\underline{77.96 (21.96)}}                    & \textcolor{blue}{\underline{8.40 (3.08)}}                                                        & \textcolor{blue}{\underline{0.18 (0.17)}}                                                        \\ \midrule
\multirow{2}{*}{\textbf{\begin{tabular}[c]{@{}c@{}}Best HP LSTM\end{tabular}} (w/ thresholding)}    & \textbf{hyper}     & \textcolor{blue}{\underline{83.16 (4.12)}}                      & \textcolor{blue}{\underline{90.77 (4.39)}}                      & 9.63 (2.20)                                                           & \textbf{\textcolor{red}{0.35 (0.16)}}                                                           \\
& \textbf{hypo}      & 24.38 (28.78)                     & 3.08 (3.22)                       & 1.75 (4.49)                                                           & \textbf{\textcolor{red}{0.12 (0.16)}}                                                           \\
\bottomrule
\end{tabular}
\caption[caption]{Alarm system performance at the selected operating threshold. Precision, recall, average detection time (minutes), and daily false alarms are reported for hyper- and hypoglycaemia. The \textbf{\textcolor{red}{best}} and \textcolor{blue}{\underline{second-best}} values are highlighted.}
\label{tab:alarm_lstm_comparison}
\end{table*}

%% file: tables/cg_ega_PH60_table.tex
\begin{table*}[tb]
\centering
\renewcommand{\arraystretch}{0.7}
\setlength{\tabcolsep}{12pt}
\scriptsize
\resizebox{\textwidth}{!}{%
\begin{tabular}{l|l|l|rrr|rrr|rrr}
\toprule
\multirow{3}{*}{\textbf{Dataset}} & \textbf{\% TIR} & \multirow{3}{*}{\textbf{Model}} & \multicolumn{3}{c}{\textbf{Time below Range (TBR)}} & \multicolumn{3}{|c}{\textbf{Time in Range (TIR)}} & \multicolumn{3}{|c}{\textbf{Time above Range (TAR)}} \\
& \textbf{\% TBR} &  &  &  &  &  &  &  &  &  \\
 & \textbf{\% TAR} & & AP & BE & EP & AP & BE & EP & AP & BE & EP \\
\midrule
\multirow{3}{*}{\textit{AI4food}} & 98.24 & Best HP LSTM & \textcolor{blue}{\underline{8.7}} & 0.7 & \textcolor{blue}{\underline{90.7}} & 93.5 & 5.4 & 1.0 & 65.9 & 25.0 & \textcolor{blue}{\underline{9.1}} \\
 & 1.55 & LinReg & 6.4 & \textcolor{blue}{\underline{0.6}} & 93.0 & \textcolor{red}{\textbf{97.1}} & \textcolor{red}{\textbf{2.4}} & \textcolor{red}{\textbf{0.5}} & \textcolor{blue}{\underline{71.8}} & \textcolor{blue}{\underline{23.6}} & \textcolor{red}{\textbf{4.7}} \\
 & 0.19 & MT-UCT & \textcolor{red}{\textbf{35.7}} & \textcolor{red}{\textbf{0.1}} & \textcolor{red}{\textbf{64.2}} & \textcolor{blue}{\underline{96.2}} & \textcolor{blue}{\underline{3.1}} & \textcolor{blue}{\underline{0.6}} & \textcolor{red}{\textbf{80.4}} & \textcolor{red}{\textbf{9.8}} & 9.8 \\
\midrule
\multirow{3}{*}{\textit{Broll}} & 70.78 & Best HP LSTM & \textcolor{red}{\textbf{0.0}} & \textcolor{red}{\textbf{0.0}} & \textcolor{red}{\textbf{100.0}} & \textcolor{blue}{\underline{78.6}} & \textcolor{blue}{\underline{17.2}} & \textcolor{blue}{\underline{4.2}} & \textcolor{blue}{\underline{53.1}} & \textcolor{blue}{\underline{29.0}} & 17.9 \\
 & 0.12 & LinReg & \textcolor{red}{\textbf{0.0}} & \textcolor{red}{\textbf{0.0}} & \textcolor{red}{\textbf{100.0}} & 75.0 & 20.1 & 4.9 & 53.0 & 30.1 & \textcolor{blue}{\underline{16.8}} \\
 & 29.09 & MT-UCT & \textcolor{red}{\textbf{0.0}} & \textcolor{red}{\textbf{0.0}} & \textcolor{red}{\textbf{100.0}} & \textcolor{red}{\textbf{80.9}} & \textcolor{red}{\textbf{15.3}} & \textcolor{red}{\textbf{3.7}} & \textcolor{red}{\textbf{58.2}} & \textcolor{red}{\textbf{27.9}} & \textcolor{red}{\textbf{13.9}} \\
\midrule
\multirow{3}{*}{\textit{Colas}} & 95.61 & Best HP LSTM & 6.3 & \textcolor{blue}{\underline{0.1}} & 93.6 & \textcolor{blue}{\underline{95.1}} & \textcolor{blue}{\underline{4.3}} & \textcolor{blue}{\underline{0.6}} & 57.0 & \textcolor{blue}{\underline{26.9}} & 16.0 \\
 & 3.79 & LinReg & \textcolor{blue}{\underline{37.7}} & \textcolor{red}{\textbf{0.0}} & \textcolor{blue}{\underline{62.3}} & 94.7 & 4.6 & 0.7 & \textcolor{blue}{\underline{77.0}} & \textcolor{red}{\textbf{11.3}} & \textcolor{blue}{\underline{11.7}} \\
 & 0.59 & MT-UCT & \textcolor{red}{\textbf{50.5}} & \textcolor{red}{\textbf{0.0}} & \textcolor{red}{\textbf{49.5}} & \textcolor{red}{\textbf{97.9}} & \textcolor{red}{\textbf{1.8}} & \textcolor{red}{\textbf{0.3}} & \textcolor{red}{\textbf{81.8}} & \textcolor{red}{\textbf{11.3}} & \textcolor{red}{\textbf{6.9}} \\
\midrule
\multirow{3}{*}{\textit{Dubosson}} & 56.84 & Best HP LSTM & 6.5 & \textcolor{red}{\textbf{0.0}} & 93.5 & \textcolor{blue}{\underline{69.9}} & \textcolor{blue}{\underline{19.0}} & \textcolor{blue}{\underline{11.1}} & \textcolor{blue}{\underline{71.6}} & \textcolor{blue}{\underline{23.5}} & \textcolor{blue}{\underline{4.9}} \\
 & 7.37 & LinReg & \textcolor{red}{\textbf{19.6}} & \textcolor{blue}{\underline{16.7}} & \textcolor{red}{\textbf{63.7}} & 42.3 & 39.4 & 18.3 & 42.4 & 48.6 & 9.1 \\
 & 35.78 & MT-UCT & \textcolor{blue}{\underline{6.6}} & \textcolor{red}{\textbf{0.0}} & \textcolor{blue}{\underline{93.4}} & \textcolor{red}{\textbf{74.7}} & \textcolor{red}{\textbf{14.9}} & \textcolor{red}{\textbf{10.4}} & \textcolor{red}{\textbf{76.5}} & \textcolor{red}{\textbf{21.0}} & \textcolor{red}{\textbf{2.5}} \\
\midrule
\multirow{3}{*}{\textit{Hall}} & 95.06 & Best HP LSTM & 6.3 & \textcolor{red}{\textbf{2.2}} & 91.5 & 83.6 & 13.2 & 3.2 & 62.0 & \textcolor{blue}{\underline{21.4}} & 16.6 \\
 & 4.10 & LinReg & \textcolor{blue}{\underline{20.4}} & 3.0 & \textcolor{blue}{\underline{76.7}} & \textcolor{red}{\textbf{91.0}} & \textcolor{red}{\textbf{7.2}} & \textcolor{red}{\textbf{1.8}} & \textcolor{red}{\textbf{71.8}} & \textcolor{red}{\textbf{14.3}} & \textcolor{blue}{\underline{13.9}} \\
 & 0.83 & MT-UCT & \textcolor{red}{\textbf{21.6}} & \textcolor{blue}{\underline{2.4}} & \textcolor{red}{\textbf{76.0}} & \textcolor{blue}{\underline{89.4}} & \textcolor{blue}{\underline{8.5}} & \textcolor{blue}{\underline{2.1}} & \textcolor{blue}{\underline{67.3}} & 27.3 & \textcolor{red}{\textbf{5.4}} \\
\midrule
\multirow{3}{*}{\textit{OhioT1DM}} & 62.98 & Best HP LSTM & 1.1 & \textcolor{red}{\textbf{0.4}} & 98.5 & 74.0 & 20.9 & 5.1 & 65.0 & 25.9 & 9.0 \\
 & 1.95 & LinReg & \textcolor{blue}{\underline{6.5}} & 1.3 & \textcolor{blue}{\underline{92.2}} & \textcolor{red}{\textbf{81.6}} & \textcolor{red}{\textbf{13.7}} & \textcolor{red}{\textbf{4.7}} & \textcolor{red}{\textbf{74.7}} & \textcolor{red}{\textbf{17.5}} & \textcolor{red}{\textbf{7.8}} \\
 & 35.10 & MT-UCT & \textcolor{red}{\textbf{14.7}} & \textcolor{blue}{\underline{0.5}} & \textcolor{red}{\textbf{84.8}} & \textcolor{blue}{\underline{76.5}} & \textcolor{blue}{\underline{18.6}} & \textcolor{blue}{\underline{5.0}} & \textcolor{blue}{\underline{68.5}} & \textcolor{blue}{\underline{23.2}} & \textcolor{blue}{\underline{8.3}} \\
\midrule
\multirow{3}{*}{\textit{ShanghaiT1DM}} & 53.53 & Best HP LSTM & 1.3 & \textcolor{red}{\textbf{1.1}} & 97.6 & \textcolor{blue}{\underline{81.2}} & \textcolor{blue}{\underline{15.8}} & \textcolor{blue}{\underline{3.0}} & \textcolor{blue}{\underline{74.1}} & \textcolor{blue}{\underline{20.8}} & \textcolor{blue}{\underline{5.1}} \\
 & 7.67 & LinReg & \textcolor{red}{\textbf{37.7}} & 7.8 & \textcolor{red}{\textbf{54.5}} & 72.3 & 22.5 & 5.2 & 72.6 & 22.3 & \textcolor{blue}{\underline{5.1}} \\
 & 38.79 & MT-UCT & \textcolor{blue}{\underline{7.3}} & \textcolor{blue}{\underline{2.1}} & \textcolor{blue}{\underline{90.6}} & \textcolor{red}{\textbf{83.1}} & \textcolor{red}{\textbf{14.0}} & \textcolor{red}{\textbf{2.9}} & \textcolor{red}{\textbf{83.3}} & \textcolor{red}{\textbf{13.1}} & \textcolor{red}{\textbf{3.7}} \\
\midrule
\multirow{3}{*}{\textit{ShanghaiT2DM}} & 78.70 & Best HP LSTM & 6.2 & \textcolor{red}{\textbf{0.4}} & 93.5 & \textcolor{blue}{\underline{89.9}} & \textcolor{blue}{\underline{8.6}} & \textcolor{blue}{\underline{1.5}} & \textcolor{blue}{\underline{73.2}} & \textcolor{blue}{\underline{20.3}} & 6.5 \\
 & 2.37 & LinReg & \textcolor{blue}{\underline{24.7}} & \textcolor{blue}{\underline{4.0}} & \textcolor{blue}{\underline{71.3}} & 84.2 & 13.6 & 2.2 & 70.4 & 23.3 & \textcolor{blue}{\underline{6.3}} \\
 & 18.93 & MT-UCT & \textcolor{red}{\textbf{32.8}} & \textcolor{red}{\textbf{0.4}} & \textcolor{red}{\textbf{66.7}} & \textcolor{red}{\textbf{92.6}} & \textcolor{red}{\textbf{6.3}} & \textcolor{red}{\textbf{1.1}} & \textcolor{red}{\textbf{82.2}} & \textcolor{red}{\textbf{13.5}} & \textcolor{red}{\textbf{4.4}} \\
\midrule
\multirow{3}{*}{\textit{T1DEXI}} & 74.57 & Best HP LSTM & 0.6 & \textcolor{red}{\textbf{0.5}} & 98.9 & 74.4 & 20.0 & 5.7 & 59.9 & 28.9 & 11.2 \\
 & 3.07 & LinReg & \textcolor{blue}{\underline{5.0}} & 2.4 & \textcolor{blue}{\underline{92.6}} & \textcolor{red}{\textbf{83.9}} & \textcolor{red}{\textbf{11.7}} & \textcolor{red}{\textbf{4.4}} & \textcolor{red}{\textbf{75.4}} & \textcolor{red}{\textbf{16.0}} & \textcolor{red}{\textbf{8.6}} \\
 & 22.34 & MT-UCT & \textcolor{red}{\textbf{8.8}} & \textcolor{blue}{\underline{1.0}} & \textcolor{red}{\textbf{90.2}} & \textcolor{blue}{\underline{77.4}} & \textcolor{blue}{\underline{17.5}} & \textcolor{blue}{\underline{5.1}} & \textcolor{blue}{\underline{65.7}} & \textcolor{blue}{\underline{24.3}} & \textcolor{blue}{\underline{10.0}} \\
\midrule
\multirow{3}{*}{\textit{Tidepool HCL}} & 76.42 & Best HP LSTM & 0.9 & \textcolor{red}{\textbf{0.3}} & 98.8 & 74.9 & 19.4 & 5.6 & 55.1 & 31.2 & 13.6 \\
 & 3.60 & LinReg & \textcolor{blue}{\underline{2.3}} & \textcolor{blue}{\underline{0.6}} & \textcolor{blue}{\underline{97.0}} & \textcolor{red}{\textbf{87.0}} & \textcolor{red}{\textbf{9.3}} & \textcolor{red}{\textbf{3.7}} & \textcolor{red}{\textbf{74.4}} & \textcolor{red}{\textbf{14.5}} & \textcolor{red}{\textbf{11.2}} \\
 & 19.97 & MT-UCT & \textcolor{red}{\textbf{7.7}} & 0.7 & \textcolor{red}{\textbf{91.6}} & \textcolor{blue}{\underline{78.6}} & \textcolor{blue}{\underline{16.4}} & \textcolor{blue}{\underline{5.0}} & \textcolor{blue}{\underline{62.2}} & \textcolor{blue}{\underline{25.4}} & \textcolor{blue}{\underline{12.5}} \\
\midrule
\multirow{3}{*}{\textit{Tidepool SAP}} & 62.64 & Best HP LSTM & 1.0 & \textcolor{red}{\textbf{0.3}} & 98.7 & 74.1 & 20.3 & 5.6 & 59.4 & 29.7 & 10.9 \\
 & 2.27 & LinReg & \textcolor{blue}{\underline{3.6}} & \textcolor{blue}{\underline{0.8}} & \textcolor{blue}{\underline{95.6}} & \textcolor{red}{\textbf{87.2}} & \textcolor{red}{\textbf{9.2}} & \textcolor{red}{\textbf{3.5}} & \textcolor{red}{\textbf{79.3}} & \textcolor{red}{\textbf{12.5}} & \textcolor{red}{\textbf{8.2}} \\
 & 35.08 & MT-UCT & \textcolor{red}{\textbf{12.2}} & 1.0 & \textcolor{red}{\textbf{86.8}} & \textcolor{blue}{\underline{77.1}} & \textcolor{blue}{\underline{17.8}} & \textcolor{blue}{\underline{5.0}} & \textcolor{blue}{\underline{66.2}} & \textcolor{blue}{\underline{24.4}} & \textcolor{blue}{\underline{9.4}} \\
\midrule
\multirow{3}{*}{\textit{Weinstock}} & 52.15 & Best HP LSTM & 1.1 & \textcolor{red}{\textbf{0.7}} & 98.2 & \textcolor{blue}{\underline{67.8}} & 23.2 & \textcolor{blue}{\underline{9.1}} & 59.5 & 26.6 & 13.9 \\
 & 7.89 & LinReg & \textcolor{blue}{\underline{6.3}} & 3.0 & \textcolor{blue}{\underline{90.7}} & \textcolor{red}{\textbf{76.8}} & \textcolor{red}{\textbf{15.7}} & \textcolor{red}{\textbf{7.5}} & \textcolor{red}{\textbf{70.7}} & \textcolor{red}{\textbf{19.3}} & \textcolor{red}{\textbf{10.0}} \\
 & 39.95 & MT-UCT & \textcolor{red}{\textbf{9.8}} & \textcolor{blue}{\underline{2.1}} & \textcolor{red}{\textbf{88.1}} & 67.5 & \textcolor{blue}{\underline{23.1}} & 9.3 & \textcolor{blue}{\underline{61.3}} & \textcolor{blue}{\underline{25.9}} & \textcolor{blue}{\underline{12.8}} \\
\midrule
\multirow{3}{*}{\textit{Average}} & 73.13 & Best HP LSTM & 3.3 & \textcolor{red}{\textbf{0.6}} & 96.1 & 79.8 & 15.6 & \textcolor{blue}{\underline{4.6}} & 63.0 & 25.8 & 11.2 \\
 & 3.81 & LinReg & \textcolor{blue}{\underline{14.2}} & 3.3 & \textcolor{blue}{\underline{82.5}} & \textcolor{blue}{\underline{81.1}} & \textcolor{blue}{\underline{14.1}} & 4.8 & \textcolor{blue}{\underline{69.5}} & \textcolor{blue}{\underline{21.1}} & \textcolor{blue}{\underline{9.4}} \\
 & 23.05 & MT-UCT & \textcolor{red}{\textbf{17.3}} & \textcolor{blue}{\underline{0.9}} & \textcolor{red}{\textbf{81.8}} & \textcolor{red}{\textbf{82.7}} & \textcolor{red}{\textbf{13.1}} & \textcolor{red}{\textbf{4.2}} & \textcolor{red}{\textbf{71.1}} & \textcolor{red}{\textbf{20.6}} & \textcolor{red}{\textbf{8.3}} \\
\bottomrule
\end{tabular}%
}
\caption{Aggregated CG-EGA percentages by model for 60-min prediction horizon. The \textbf{\textcolor{red}{best}} and \textcolor{blue}{\underline{second-best}} values are highlighted. The second column reports the dataset-level glycaemic distributions, with the three values corresponding to time in range (TIR, 70–180 mg/dL), time below range (TBR, $< 70$ mg/dL), and time above range (TAR, $>180$ mg/dL), respectively. AP denotes Accurate Predictions (higher is better), BE denotes Benign Errors (lower is better), and EP denotes Erroneous Predictions (lower is better).}
\label{tab:aggregated-cgega-horizon-12}
\end{table*}

%% file: tables/cg_ega_PH120_table.tex
\begin{table*}[tb]
\centering
\renewcommand{\arraystretch}{0.7}
\setlength{\tabcolsep}{12pt}
\scriptsize
\resizebox{\textwidth}{!}{%
\begin{tabular}{l|l|l|rrr|rrr|rrr}
\toprule
\multirow{3}{*}{\textbf{Dataset}} & \textbf{\% TIR} & \multirow{3}{*}{\textbf{Model}} & \multicolumn{3}{c}{\textbf{Time below Range (TBR)}} & \multicolumn{3}{|c}{\textbf{Time in Range (TIR)}} & \multicolumn{3}{|c}{\textbf{Time above Range (TAR)}} \\
 & \textbf{\% TBR} & &  &  &  &  &  &  &  &  &  \\
 & \textbf{\% TAR} &  & AP & BE & EP & AP & BE & EP & AP & BE & EP \\
\midrule
\multirow{3}{*}{\textit{AI4food}} & 98.24 & Best HP LSTM & 0.0 & \textcolor{red}{\textbf{0.0}} & 100.0 & 97.0 & 2.8 & \textcolor{blue}{\underline{0.2}} & \textcolor{red}{\textbf{87.0}} & \textcolor{red}{\textbf{12.5}} & 0.5 \\
 & 1.55 & LinReg & \textcolor{blue}{\underline{0.7}} & \textcolor{blue}{\underline{0.1}} & \textcolor{blue}{\underline{99.3}} & \textcolor{red}{\textbf{98.5}} & \textcolor{red}{\textbf{1.4}} & \textcolor{red}{\textbf{0.1}} & 82.4 & 17.6 & \textcolor{red}{\textbf{0.0}} \\
 & 0.19 & MT-UCT & \textcolor{red}{\textbf{20.3}} & \textcolor{blue}{\underline{0.1}} & \textcolor{red}{\textbf{79.7}} & \textcolor{blue}{\underline{98.2}} & \textcolor{blue}{\underline{1.7}} & \textcolor{red}{\textbf{0.1}} & \textcolor{blue}{\underline{86.8}} & \textcolor{blue}{\underline{12.8}} & \textcolor{blue}{\underline{0.3}} \\
\midrule
\multirow{3}{*}{\textit{Broll}} & 70.78 & Best HP LSTM & \textcolor{red}{\textbf{0.0}} & \textcolor{red}{\textbf{0.0}} & \textcolor{red}{\textbf{100.0}} & \textcolor{blue}{\underline{78.0}} & \textcolor{blue}{\underline{17.0}} & 4.9 & \textcolor{blue}{\underline{44.7}} & \textcolor{red}{\textbf{22.2}} & 33.2 \\
 & 0.12 & LinReg & \textcolor{red}{\textbf{0.0}} & \textcolor{red}{\textbf{0.0}} & \textcolor{red}{\textbf{100.0}} & 72.2 & 23.0 & \textcolor{blue}{\underline{4.8}} & 43.6 & \textcolor{blue}{\underline{27.0}} & \textcolor{blue}{\underline{29.4}} \\
 & 29.09 & MT-UCT & \textcolor{red}{\textbf{0.0}} & \textcolor{red}{\textbf{0.0}} & \textcolor{red}{\textbf{100.0}} & \textcolor{red}{\textbf{85.8}} & \textcolor{red}{\textbf{11.3}} & \textcolor{red}{\textbf{2.9}} & \textcolor{red}{\textbf{60.9}} & \textcolor{red}{\textbf{22.2}} & \textcolor{red}{\textbf{16.9}} \\
\midrule
\multirow{3}{*}{\textit{Colas}} & 95.61 & Best HP LSTM & 0.0 & \textcolor{red}{\textbf{0.0}} & 100.0 & \textcolor{blue}{\underline{97.9}} & \textcolor{blue}{\underline{1.9}} & \textcolor{blue}{\underline{0.2}} & \textcolor{blue}{\underline{84.0}} & \textcolor{blue}{\underline{13.9}} & \textcolor{blue}{\underline{2.2}} \\
 & 3.79 & LinReg & \textcolor{blue}{\underline{1.3}} & \textcolor{red}{\textbf{0.0}} & \textcolor{blue}{\underline{98.7}} & 97.3 & 2.5 & \textcolor{blue}{\underline{0.2}} & \textcolor{red}{\textbf{90.7}} & \textcolor{red}{\textbf{6.9}} & 2.4 \\
 & 0.59 & MT-UCT & \textcolor{red}{\textbf{7.8}} & \textcolor{red}{\textbf{0.0}} & \textcolor{red}{\textbf{92.2}} & \textcolor{red}{\textbf{99.0}} & \textcolor{red}{\textbf{1.0}} & \textcolor{red}{\textbf{0.1}} & 83.5 & 16.5 & \textcolor{red}{\textbf{0.0}} \\
\midrule
\multirow{3}{*}{\textit{Dubosson}} & 56.84 & Best HP LSTM & \textcolor{red}{\textbf{0.0}} & \textcolor{red}{\textbf{0.0}} & \textcolor{blue}{\underline{100.0}} & \textcolor{blue}{\underline{79.7}} & \textcolor{blue}{\underline{12.4}} & \textcolor{blue}{\underline{7.9}} & \textcolor{blue}{\underline{64.2}} & \textcolor{blue}{\underline{23.9}} & \textcolor{blue}{\underline{11.9}} \\
 & 7.37 & LinReg & \textcolor{red}{\textbf{0.0}} & \textcolor{blue}{\underline{1.7}} & \textcolor{red}{\textbf{98.3}} & 42.9 & 38.0 & 19.1 & 39.1 & 50.2 & \textcolor{red}{\textbf{10.7}} \\
 & 35.78 & MT-UCT & \textcolor{red}{\textbf{0.0}} & \textcolor{red}{\textbf{0.0}} & \textcolor{blue}{\underline{100.0}} & \textcolor{red}{\textbf{83.0}} & \textcolor{red}{\textbf{10.4}} & \textcolor{red}{\textbf{6.6}} & \textcolor{red}{\textbf{76.5}} & \textcolor{red}{\textbf{12.8}} & \textcolor{red}{\textbf{10.7}} \\
\midrule
\multirow{3}{*}{\textit{Hall}} & 95.06 & Best HP LSTM & 0.0 & \textcolor{red}{\textbf{0.0}} & 100.0 & 90.1 & 8.5 & 1.5 & \textcolor{blue}{\underline{83.9}} & \textcolor{blue}{\underline{14.3}} & \textcolor{blue}{\underline{1.8}} \\
 & 4.10 & LinReg & \textcolor{blue}{\underline{5.1}} & \textcolor{blue}{\underline{0.2}} & \textcolor{blue}{\underline{94.7}} & \textcolor{blue}{\underline{94.0}} & \textcolor{blue}{\underline{5.2}} & \textcolor{blue}{\underline{0.7}} & \textcolor{red}{\textbf{84.8}} & \textcolor{red}{\textbf{11.6}} & 3.6 \\
 & 0.83 & MT-UCT & \textcolor{red}{\textbf{14.2}} & 2.3 & \textcolor{red}{\textbf{83.5}} & \textcolor{red}{\textbf{94.3}} & \textcolor{red}{\textbf{5.1}} & \textcolor{red}{\textbf{0.6}} & \textcolor{blue}{\underline{83.9}} & 15.2 & \textcolor{red}{\textbf{0.9}} \\
\midrule
\multirow{3}{*}{\textit{OhioT1DM}} & 62.98 & Best HP LSTM & \textcolor{blue}{\underline{0.1}} & \textcolor{red}{\textbf{0.0}} & \textcolor{blue}{\underline{99.9}} & \textcolor{blue}{\underline{76.8}} & \textcolor{blue}{\underline{18.5}} & \textcolor{blue}{\underline{4.7}} & 62.1 & 22.9 & 15.0 \\
 & 1.95 & LinReg & 0.0 & \textcolor{red}{\textbf{0.0}} & 100.0 & \textcolor{red}{\textbf{82.8}} & \textcolor{red}{\textbf{12.9}} & \textcolor{red}{\textbf{4.3}} & \textcolor{red}{\textbf{72.6}} & \textcolor{red}{\textbf{14.0}} & \textcolor{blue}{\underline{13.4}} \\
 & 35.10 & MT-UCT & \textcolor{red}{\textbf{0.9}} & \textcolor{red}{\textbf{0.0}} & \textcolor{red}{\textbf{99.1}} & 76.3 & \textcolor{blue}{\underline{18.5}} & 5.2 & \textcolor{blue}{\underline{66.5}} & \textcolor{blue}{\underline{21.0}} & \textcolor{red}{\textbf{12.5}} \\
\midrule
\multirow{3}{*}{\textit{ShanghaiT1DM}} & 53.53 & Best HP LSTM & 0.0 & \textcolor{red}{\textbf{0.3}} & 99.7 & \textcolor{blue}{\underline{83.2}} & \textcolor{blue}{\underline{12.6}} & \textcolor{red}{\textbf{4.2}} & \textcolor{blue}{\underline{65.0}} & \textcolor{blue}{\underline{20.6}} & 14.4 \\
 & 7.67 & LinReg & \textcolor{red}{\textbf{1.3}} & \textcolor{blue}{\underline{1.8}} & \textcolor{red}{\textbf{96.9}} & 61.2 & 30.0 & 8.8 & 59.0 & 28.7 & \textcolor{blue}{\underline{12.4}} \\
 & 38.79 & MT-UCT & \textcolor{blue}{\underline{0.6}} & \textcolor{red}{\textbf{0.3}} & \textcolor{blue}{\underline{99.1}} & \textcolor{red}{\textbf{83.9}} & \textcolor{red}{\textbf{11.5}} & \textcolor{blue}{\underline{4.7}} & \textcolor{red}{\textbf{80.1}} & \textcolor{red}{\textbf{11.1}} & \textcolor{red}{\textbf{8.9}} \\
\midrule
\multirow{3}{*}{\textit{ShanghaiT2DM}} & 78.70 & Best HP LSTM & 0.1 & \textcolor{red}{\textbf{0.0}} & 99.9 & \textcolor{blue}{\underline{90.7}} & \textcolor{blue}{\underline{7.9}} & \textcolor{blue}{\underline{1.4}} & \textcolor{blue}{\underline{76.2}} & \textcolor{blue}{\underline{14.9}} & \textcolor{blue}{\underline{8.9}} \\
 & 2.37 & LinReg & \textcolor{blue}{\underline{2.6}} & \textcolor{blue}{\underline{1.0}} & \textcolor{blue}{\underline{96.4}} & 85.4 & 12.1 & 2.4 & 74.9 & 15.1 & 10.0 \\
 & 18.93 & MT-UCT & \textcolor{red}{\textbf{7.6}} & \textcolor{red}{\textbf{0.0}} & \textcolor{red}{\textbf{92.4}} & \textcolor{red}{\textbf{93.6}} & \textcolor{red}{\textbf{5.3}} & \textcolor{red}{\textbf{1.1}} & \textcolor{red}{\textbf{85.6}} & \textcolor{red}{\textbf{9.5}} & \textcolor{red}{\textbf{4.9}} \\
\midrule
\multirow{3}{*}{\textit{T1DEXI}} & 74.57 & Best HP LSTM & 0.0 & \textcolor{red}{\textbf{0.0}} & 100.0 & 78.7 & 16.4 & 4.9 & 60.9 & 23.0 & 16.1 \\
 & 3.07 & LinReg & \textcolor{blue}{\underline{0.2}} & \textcolor{blue}{\underline{0.1}} & \textcolor{blue}{\underline{99.7}} & \textcolor{red}{\textbf{87.6}} & \textcolor{red}{\textbf{9.5}} & \textcolor{red}{\textbf{2.9}} & \textcolor{red}{\textbf{73.7}} & \textcolor{red}{\textbf{12.1}} & \textcolor{blue}{\underline{14.2}} \\
 & 22.34 & MT-UCT & \textcolor{red}{\textbf{1.0}} & 0.2 & \textcolor{red}{\textbf{98.9}} & \textcolor{blue}{\underline{79.9}} & \textcolor{blue}{\underline{15.6}} & \textcolor{blue}{\underline{4.5}} & \textcolor{blue}{\underline{65.8}} & \textcolor{blue}{\underline{20.7}} & \textcolor{red}{\textbf{13.6}} \\
\midrule
\multirow{3}{*}{\textit{Tidepool HCL}} & 76.42 & Best HP LSTM & \textcolor{blue}{\underline{0.0}} & \textcolor{red}{\textbf{0.0}} & 100.0 & 80.7 & 14.9 & 4.3 & 59.7 & 22.1 & 18.2 \\
 & 3.60 & LinReg & \textcolor{blue}{\underline{0.0}} & \textcolor{red}{\textbf{0.0}} & \textcolor{blue}{\underline{99.9}} & \textcolor{red}{\textbf{90.6}} & \textcolor{red}{\textbf{7.8}} & \textcolor{red}{\textbf{1.6}} & \textcolor{red}{\textbf{73.0}} & \textcolor{red}{\textbf{11.6}} & \textcolor{red}{\textbf{15.5}} \\
 & 19.97 & MT-UCT & \textcolor{red}{\textbf{1.1}} & \textcolor{blue}{\underline{0.1}} & \textcolor{red}{\textbf{98.8}} & \textcolor{blue}{\underline{82.6}} & \textcolor{blue}{\underline{13.7}} & \textcolor{blue}{\underline{3.7}} & \textcolor{blue}{\underline{64.1}} & \textcolor{blue}{\underline{19.7}} & \textcolor{blue}{\underline{16.2}} \\
\midrule
\multirow{3}{*}{\textit{Tidepool SAP}} & 62.64 & Best HP LSTM & 0.0 & \textcolor{red}{\textbf{0.0}} & 100.0 & 78.3 & 16.8 & 5.0 & 60.8 & 23.4 & 15.8 \\
 & 2.27 & LinReg & \textcolor{blue}{\underline{0.1}} & \textcolor{red}{\textbf{0.0}} & \textcolor{blue}{\underline{99.9}} & \textcolor{red}{\textbf{89.3}} & \textcolor{red}{\textbf{8.3}} & \textcolor{red}{\textbf{2.5}} & \textcolor{red}{\textbf{76.4}} & \textcolor{red}{\textbf{10.5}} & \textcolor{red}{\textbf{13.0}} \\
 & 35.08 & MT-UCT & \textcolor{red}{\textbf{1.4}} & \textcolor{blue}{\underline{0.2}} & \textcolor{red}{\textbf{98.4}} & \textcolor{blue}{\underline{79.1}} & \textcolor{blue}{\underline{16.2}} & \textcolor{blue}{\underline{4.6}} & \textcolor{blue}{\underline{65.6}} & \textcolor{blue}{\underline{20.9}} & \textcolor{blue}{\underline{13.5}} \\
\midrule
\multirow{3}{*}{\textit{Weinstock}} & 52.15 & Best HP LSTM & \textcolor{blue}{\underline{0.0}} & \textcolor{red}{\textbf{0.0}} & \textcolor{blue}{\underline{100.0}} & 70.8 & \textcolor{blue}{\underline{19.8}} & 9.3 & 56.7 & 24.2 & 19.0 \\
 & 7.89 & LinReg & \textcolor{blue}{\underline{0.0}} & \textcolor{blue}{\underline{0.1}} & \textcolor{red}{\textbf{99.8}} & \textcolor{red}{\textbf{78.1}} & \textcolor{red}{\textbf{14.6}} & \textcolor{red}{\textbf{7.3}} & \textcolor{red}{\textbf{68.7}} & \textcolor{red}{\textbf{16.5}} & \textcolor{red}{\textbf{14.8}} \\
 & 39.95 & MT-UCT & \textcolor{red}{\textbf{0.1}} & \textcolor{blue}{\underline{0.1}} & \textcolor{red}{\textbf{99.8}} & \textcolor{blue}{\underline{71.2}} & 19.9 & \textcolor{blue}{\underline{8.9}} & \textcolor{blue}{\underline{61.9}} & \textcolor{blue}{\underline{21.6}} & \textcolor{blue}{\underline{16.5}} \\
\midrule
\multirow{3}{*}{\textit{Average}} & 73.13 & Best HP LSTM & 0.0 & \textcolor{red}{\textbf{0.0}} & 100.0 & \textcolor{blue}{\underline{83.5}} & \textcolor{blue}{\underline{12.5}} & \textcolor{blue}{\underline{4.0}} & 67.1 & 19.8 & 13.1 \\
 & 3.81 & LinReg & \textcolor{blue}{\underline{1.0}} & 0.4 & \textcolor{blue}{\underline{98.6}} & 81.7 & 13.8 & 4.6 & \textcolor{blue}{\underline{69.9}} & \textcolor{blue}{\underline{18.5}} & \textcolor{blue}{\underline{11.6}} \\
 & 23.05 & MT-UCT & \textcolor{red}{\textbf{4.6}} & \textcolor{blue}{\underline{0.3}} & \textcolor{red}{\textbf{95.2}} & \textcolor{red}{\textbf{85.6}} & \textcolor{red}{\textbf{10.8}} & \textcolor{red}{\textbf{3.6}} & \textcolor{red}{\textbf{73.4}} & \textcolor{red}{\textbf{17.0}} & \textcolor{red}{\textbf{9.6}} \\
\bottomrule
\end{tabular}%
}
\caption{Aggregated CG-EGA percentages by model for 120-min prediction horizon. The \textbf{\textcolor{red}{best}} and \textcolor{blue}{\underline{second-best}} values are highlighted. The second column reports the dataset-level glycaemic distributions, with the three values corresponding to time in range (TIR, 70–180 mg/dL), time below range (TBR, $< 70$ mg/dL), and time above range (TAR, $>180$ mg/dL), respectively. AP denotes Accurate Predictions (higher is better), BE denotes Benign Errors (lower is better), and EP denotes Erroneous Predictions (lower is better).}
\label{tab:aggregated-cgega-horizon-24}
\end{table*}

%% file: tables/alarm_table.tex
\begin{table}[tb]
\centering
\resizebox{\columnwidth}{!}{%
\begin{tabular}{c|c|c|c|c|c}
\toprule
\textbf{Threshold}             & \textbf{Condition} & \textbf{Precision} & \textbf{Recall} & \textbf{\begin{tabular}[c]{@{}c@{}}Detection Time\\ (min)\end{tabular}} & \textbf{\begin{tabular}[c]{@{}c@{}}Daily False  \\ Alarms\end{tabular}} \\ 
\midrule
\multirow{2}{*}{\textbf{0.2}}  & \textbf{hyper}     & 54.572 (6.502)     & 79.028 (11.719) & 24.342 (5.304)                                                          & 1.213 (0.488)                                                           \\
                               & \textbf{hypo}      & 38.718 (11.663)    & 85.236 (14.828) & 25.248 (5.924)                                                          & 1.071 (0.687)                                                           \\ 
                               \midrule
\multirow{2}{*}{\textbf{0.35}} & \textbf{hyper}     & 72.317 (5.155)     & 90.370 (6.358)  & 17.971 (4.466)                                                          & 0.672 (0.310)                                                           \\
                               & \textbf{hypo}      & 55.565 (12.463)    & 89.927 (14.391) & 18.452 (5.261)                                                          & 0.599 (0.444)                                                           \\ 
                               \midrule
\multirow{2}{*}{\textbf{0.5}}  & \textbf{hyper}     & 83.574 (3.800)     & 94.305 (3.411)  & 12.479 (3.731)                                                          & 0.364 (0.186)                                                           \\
                               & \textbf{hypo}      & 70.308 (13.288)    & 84.103 (16.905) & 12.874 (4.480)                                                          & 0.313 (0.260)                                                           \\ 
                               \midrule
\multirow{2}{*}{\textbf{0.65}} & \textbf{hyper}     & 88.503 (4.738)     & 91.961 (5.817)  & 7.926 (2.582)                                                           & 0.234 (0.125)                                                           \\
                               & \textbf{hypo}      & 77.691 (17.534)    & 66.101 (24.099) & 8.011 (3.136)                                                           & 0.158 (0.150)                                                           \\ 
                               \midrule
\multirow{2}{*}{\textbf{0.8}}  & \textbf{hyper}     & 83.971 (5.515)     & 80.360 (11.845) & 4.034 (1.480)                                                           & 0.289 (0.143)                                                           \\
                               & \textbf{hypo}      & 62.840 (25.251)    & 34.916 (22.793) & 3.853 (2.534)                                                           & 0.150 (0.171)                                                           \\ 
                               \bottomrule
\end{tabular}
}
\caption[caption]{\textbf{Alarm system performance across event probability thresholds.} Precision, recall, average detection time (minutes), and daily false alarms are reported for hyper- and hypoglycaemia at probability thresholds ranging from 0.2 to 0.8. Lower probability thresholds increase sensitivity and earlier detection but at the expense of higher false alarm rates, whereas higher thresholds yield fewer false alarms and higher precision but reduced recall, especially for hypoglycaemia events.}
\label{tab:alarm_table}
\end{table}